\documentclass{article}
\usepackage[T1]{fontenc}
\makeatletter
\usepackage[verbose=true,letterpaper]{geometry}
\AtBeginDocument{
  \newgeometry{
    textheight=9in,
    textwidth=6.5in,
    top=1in,
    headheight=14pt,
    headsep=25pt,
    footskip=30pt
  }
}

\usepackage{fancyhdr}
\fancyheadoffset{0pt}
\def\keywordname{{\bfseries \emph Keywords}}%
\def\keywords#1{\par\addvspace\medskipamount{\rightskip=0pt plus1cm
\def\and{\ifhmode\unskip\nobreak\fi\ $\cdot$
}\noindent\keywordname\enspace\ignorespaces#1\par}}

\renewcommand{\normalsize}{%
  \@setfontsize\normalsize\@xpt\@xipt
  \abovedisplayskip      7\p@ \@plus 2\p@ \@minus 5\p@
  \abovedisplayshortskip \z@ \@plus 3\p@
  \belowdisplayskip      \abovedisplayskip
  \belowdisplayshortskip 4\p@ \@plus 3\p@ \@minus 3\p@
}
\normalsize
\renewcommand{\small}{%
  \@setfontsize\small\@ixpt\@xpt
  \abovedisplayskip      6\p@ \@plus 1.5\p@ \@minus 4\p@
  \abovedisplayshortskip \z@  \@plus 2\p@
  \belowdisplayskip      \abovedisplayskip
  \belowdisplayshortskip 3\p@ \@plus 2\p@   \@minus 2\p@
}
\renewcommand{\footnotesize}{\@setfontsize\footnotesize\@ixpt\@xpt}
\renewcommand{\scriptsize}{\@setfontsize\scriptsize\@viipt\@viiipt}
\renewcommand{\tiny}{\@setfontsize\tiny\@vipt\@viipt}
\renewcommand{\large}{\@setfontsize\large\@xiipt{14}}
\renewcommand{\Large}{\@setfontsize\Large\@xivpt{16}}
\renewcommand{\LARGE}{\@setfontsize\LARGE\@xviipt{20}}
\renewcommand{\huge}{\@setfontsize\huge\@xxpt{23}}
\renewcommand{\Huge}{\@setfontsize\Huge\@xxvpt{28}}

\providecommand{\section}{}
\renewcommand{\section}{%
  \@startsection{section}{1}{\z@}%
                {-2.0ex \@plus -0.5ex \@minus -0.2ex}%
                { 1.5ex \@plus  0.3ex \@minus  0.2ex}%
                {\large\bf\raggedright}%
}
\providecommand{\subsection}{}
\renewcommand{\subsection}{%
  \@startsection{subsection}{2}{\z@}%
                {-1.8ex \@plus -0.5ex \@minus -0.2ex}%
                { 0.8ex \@plus  0.2ex}%
                {\normalsize\bf\raggedright}%
}
\providecommand{\subsubsection}{}
\renewcommand{\subsubsection}{%
  \@startsection{subsubsection}{3}{\z@}%
                {-1.5ex \@plus -0.5ex \@minus -0.2ex}%
                { 0.5ex \@plus  0.2ex}%
                {\normalsize\bf\raggedright}%
}
\providecommand{\paragraph}{}
\renewcommand{\paragraph}{%
  \@startsection{paragraph}{4}{\z@}%
                {1.5ex \@plus 0.5ex \@minus 0.2ex}%
                {-1em}%
                {\normalsize\bf}%
}
\providecommand{\subparagraph}{}
\renewcommand{\subparagraph}{%
  \@startsection{subparagraph}{5}{\z@}%
                {1.5ex \@plus 0.5ex \@minus 0.2ex}%
                {-1em}%
                {\normalsize\bf}%
}

\newlength{\@abovecaptionskip}
\newlength{\@belowcaptionskip}

\renewenvironment{table}
  {\setlength{\abovecaptionskip}{\@belowcaptionskip}%
   \setlength{\belowcaptionskip}{\@abovecaptionskip}%
   \@float{table}}
  {\end@float}

\renewcommand{\footnoterule}{\kern-3\p@ \hrule width 12pc \kern 2.6\p@}
\def\@listi  {\leftmargin\leftmargini}
\def\@listii {\leftmargin\leftmarginii
              \labelwidth\leftmarginii
              \advance\labelwidth-\labelsep
              \topsep  2\p@ \@plus 1\p@    \@minus 0.5\p@
              \parsep  1\p@ \@plus 0.5\p@ \@minus 0.5\p@
              \itemsep \parsep}
\def\@listiii{\leftmargin\leftmarginiii
              \labelwidth\leftmarginiii
              \advance\labelwidth-\labelsep
              \topsep    1\p@ \@plus 0.5\p@ \@minus 0.5\p@
              \parsep    \z@
              \partopsep 0.5\p@ \@plus 0\p@ \@minus 0.5\p@
              \itemsep \topsep}
\def\@listiv {\leftmargin\leftmarginiv
              \labelwidth\leftmarginiv
              \advance\labelwidth-\labelsep}
\def\@listv  {\leftmargin\leftmarginv
              \labelwidth\leftmarginv
              \advance\labelwidth-\labelsep}
\def\@listvi {\leftmargin\leftmarginvi
              \labelwidth\leftmarginvi
              \advance\labelwidth-\labelsep}

\providecommand{\maketitle}{}
\renewcommand{\maketitle}{%
  \par
  \begingroup
    \renewcommand{\thefootnote}{\fnsymbol{footnote}}
    \renewcommand{\@makefnmark}{\hbox to \z@{$^{\@thefnmark}$\hss}}
    \long\def\@makefntext##1{%
      \parindent 1em\noindent
      \hbox to 1.8em{\hss $\m@th ^{\@thefnmark}$}##1
    }
    \thispagestyle{empty}
    \@maketitle
    \@thanks
  \endgroup
  \let\maketitle\relax
  \let\thanks\relax
}

\newcommand{\@toptitlebar}{
  \hrule height 2\p@
  \vskip 0.25in
  \vskip -\parskip%
}
\newcommand{\@bottomtitlebar}{
  \vskip 0.29in
  \vskip -\parskip
  \hrule height 2\p@
  \vskip 0.09in%
}

\providecommand{\@maketitle}{}
\renewcommand{\@maketitle}{%
  \vbox{%
    \hsize\textwidth
    \linewidth\hsize
    \vskip 0.1in
    \@toptitlebar
    \centering
    {\LARGE\sc \@title\par}
    \@bottomtitlebar
    \vskip 0.1in
    \def\And{%
      \end{tabular}\hfil\linebreak[0]\hfil%
      \begin{tabular}[t]{c}\bf\rule{\z@}{24\p@}\ignorespaces%
    }
    \def\AND{%
      \end{tabular}
      \begin{tabular}[t]{c}\bf\rule{\z@}{24\p@}\ignorespaces%
    }
    \begin{tabular}[t]{c}\bf\rule{\z@}{24\p@}\@author\end{tabular}%
  \vskip 0.4in \@minus 0.1in \center{ }   \vskip 0.2in %\today
  }
}

\newcommand{\ftype@noticebox}{8}
\newcommand{\@notice}{%
  \enlargethispage{2\baselineskip}%
  \@float{noticebox}[b]%
    \footnotesize\@noticestring%
  \end@float%
}

\renewenvironment{abstract}
{
  \centerline
  {\large \bfseries \scshape Abstract}
  \begin{quote}
}
{
  \end{quote}
}
\makeatother
\usepackage[utf8]{inputenc}
\usepackage[T1]{fontenc}
\usepackage{placeins}
\usepackage{cite}
\usepackage{microtype}

\usepackage{textcomp}
\date{}
\usepackage{amsmath,amssymb,amsfonts}
\usepackage{graphicx}
\usepackage{pgfplots}
\pgfplotsset{compat=1.17}
\usepackage{booktabs}
\usepackage{multirow}
\usepackage{url}
\usepackage[normalem]{ulem} % for \uline (second-best)
\usepackage{xcolor}
\usepackage{hyperref}
\usepackage{booktabs}

\newcommand{\best}[1]{\textbf{#1}}

\usepackage{adjustbox}
\newcommand{\suppref}[1]{\ref{#1}}
\title{Beyond Hard Transcripts: A Continuous Interface to Pre-trained TTS for Dysarthric Speech Reconstruction}

\author{Haoshen Wang$^{1}$, Shuai Wang$^{3,4}$, Nizhuan Wang$^{1,2,*}$, and Wai Ting Siok$^{1,*}$}

\begin{document}
\maketitle
\begin{center}

\small $^{1}$The Hong Kong Polytechnic University, Hong Kong SAR, China\\
\small $^{2}$Shenzhen SolidMind Technology Co., Ltd., Shenzhen 518057, China\\
\small $^{3}$Nanjing University, China\\
\small $^{4}$Shenzhen Loop Area Institute, China\\[3pt]
\small \texttt{haoshen.wang@connect.polyu.hk}, \texttt{shuaiwang@nju.edu.cn}\\
\small \texttt{nizhuan.wang@polyu.edu.hk}, \texttt{wai-ting.siok@polyu.edu.hk}\\
\small $^{*}$Corresponding authors
\end{center}

\begin{abstract}
Dysarthria is a motor speech disorder that impairs speech intelligibility through imprecise articulation and atypical timing. Dysarthric speech reconstruction (DSR) aims to restore intelligibility so that listeners can recover the speaker's intended message. However, recognition--synthesis cascades can propagate transcription errors, while direct speech-to-speech systems face the joint challenge of recovering the intended words from impaired speech and rendering them with clear articulation, appropriate duration, and natural prosody. To address this, we propose Continuous-Prefix Dysarthric Speech Reconstruction (CP-DSR), a modular framework that uses linguistic alignment to guide pre-trained text-to-speech (TTS) models while retaining acoustic cues from the source speech. Specifically, using connectionist temporal classification (CTC) alignment, we discard blank-aligned frames and pool the encoder features within each run of identical non-blank labels into one vector, reducing the influence of prolonged sounds. A speech adaptor maps these vectors to a continuous prefix, allowing each TTS backbone to generate speech with its learned timing and prosody. We further refine the generator with group relative policy optimization (GRPO), rewarding reconstructions whose ASR transcripts more closely match the intended words. We evaluate CP-DSR with four pre-trained TTS backbones on TORGO. All four variants outperform the strongest baseline, fine-tuned ASR--TTS, with the best variant achieving 30.43\% word error rate (WER) versus 40.51\% for the baseline. This variant also outperforms the strongest published comparator on UASpeech isolated-word reconstruction (57.38\% vs.\ 62.19\% WER) and achieves the lowest overall character error rate (41.88\%) among the reconstruction systems compared on Mandarin CDSD. Listening samples, code, and baseline implementations are available at \url{https://mors20.github.io/CP-DSR/}.
\end{abstract}


\section{Introduction}

%% dysarthria是什么
%% 为什么需要DSR? DSR应该关注什么

Dysarthria is a motor speech disorder caused by damage to the nervous system that impairs control of the muscles used for speech~\cite{duffy2019motor}. Imprecise articulation and irregular timing can make speech difficult to understand, limiting a speaker's ability to express everyday needs, participate in conversations, and communicate independently. Dysarthric speech reconstruction (DSR) aims to ease these barriers by producing a clearer version of an utterance while preserving what the speaker intended to say~\cite{wang2020e2edsr,wang2024unitdsr}. Because successful communication depends on listeners understanding the speaker's intended message, preserving linguistic content is a primary goal of DSR.

%% 已有的两种范式是什么？ ASR+TTS, Speech2Speech
%% 分别有什么问题，什么现象。 ASR-TTS太硬，错误传导。 Speech2speech太软，没有内容anchor, 且同时恢复内容和duration较难。引出我们的motavation

Two common approaches to dysarthric speech reconstruction are ASR--TTS cascades and direct speech-to-speech reconstruction. The main limitation of an ASR--TTS cascade is that recognition errors can propagate directly into the synthesized speech. The synthesizer takes a single transcript as input~\cite{wang2020e2edsr}, so if the recognizer selects the wrong word, the acoustic cues that might support the intended word are no longer available to the synthesizer. Direct speech-to-speech systems must recover the speaker's intended words from speech affected by imprecise articulation and atypical timing. Representations such as phonetic posteriorgrams~\cite{wang2022asadsr} and normalized discrete speech units~\cite{wang2024unitdsr} provide cues to sound identity. A central challenge is to retain the acoustic detail that distinguishes words while reducing the influence of prolonged sounds on reconstruction. Can linguistic alignment preserve cues to the intended words and reduce sensitivity to source duration, leaving prosody to the pre-trained TTS model?

%% 我们的motivation是什么:CTC提供语言anchor, blank discarding恢复duration, pre-trained TTS恢复prosody。 方法是什么？

We propose Continuous-Prefix Dysarthric Speech Reconstruction (CP-DSR), a framework for adapting pre-trained autoregressive TTS models based on three design principles. First, we use connectionist temporal classification (CTC)~\cite{graves2006ctc} to provide explicit linguistic anchors. The CTC labels indicate which frames belong together. For each group, the TTS model receives a continuous representation derived from the original encoder features. Second, we reduce the influence of atypical source duration by discarding blank-aligned frames and averaging the features within each consecutive run of an identical non-blank label. A prolonged run thus contributes one content vector regardless of how many frames it occupies. Third, we draw on the prosody learned by pre-trained TTS models to generate speech with natural timing and rhythm. A speech adaptor maps the pooled vectors into the selected backbone's embedding space as a soft prefix, leaving the generator free to assign output durations. To keep generation focused on the intended words, we use an auxiliary generation-side CTC loss during supervised adaptation and then refine the generator with group relative policy optimization (GRPO)~\cite{shao2024deepseekmath}, rewarding reconstructions whose ASR transcripts more closely match the reference.

Our contributions are fourfold.
\begin{itemize}

\item \textbf{A shared interface across pre-trained TTS backbones.}
We introduce CP-DSR, a modular framework for reconstructing dysarthric speech without an intermediate transcript at inference. CTC alignments guide the pooling of continuous speech features, and a backbone-specific adaptor maps the pooled features to a soft prefix. This interface allows Qwen3-TTS~\cite{hu2026qwen3}, GPT-SoVITS~\cite{gptsovits}, VALL-E~\cite{wang2023valle}, and CosyVoice2~\cite{du2024cosyvoice2}  to retain their native speech generation components.

\item \textbf{GRPO refinement for content accuracy.}
To our knowledge, we are the first to apply GRPO to speech generation for dysarthric speech reconstruction. We reward sampled reconstructions whose ASR transcripts more closely match the reference, reducing TORGO~\cite{rudzicz2012torgo} WER for three of the four TTS backbones.

\item \textbf{Improved content accuracy across three DSR benchmarks.}
We compare CP-DSR with representative DSR methods across three datasets. On TORGO, all four backbones outperform ASR--TTS, unit-based, and flow-matching baselines, with CosyVoice2 achieving 30.43\% WER versus 40.51\% for the strongest baseline. On UASpeech~\cite{kim2008uaspeech}, CP-DSR with CosyVoice2 outperforms the strongest published comparator for isolated words (57.38\% vs.\ 62.19\% WER). On Mandarin CDSD~\cite{wang2023cdsd}, it achieves the lowest overall CER (41.88\%) among the reconstruction systems compared.

\item \textbf{An open-source framework for DSR.}
We address the limited availability of open-source DSR implementations by releasing the CP-DSR code, enabling researchers to reproduce our results, benchmark new methods, and extend the framework to other TTS backbones.

\end{itemize}

% =========================================================================
\section{Related Work}
% =========================================================================

\subsection{Dysarthric Speech Reconstruction}

Existing DSR systems use either ASR--TTS cascades or direct speech-to-speech reconstruction. In a conventional cascade, recognition errors can propagate to synthesis because the transcript is the synthesizer's only source of linguistic content~\cite{wang2020e2edsr}. Re-Sonance~\cite{wu2026resonance} addresses this problem by revising the transcript with a language model before synthesis. E2E-SDSR~\cite{wu2025simultaneous} passes both encoder and decoder features from a streaming recognizer to the synthesizer, retaining acoustic evidence that a transcript alone would discard.

Direct speech-to-speech systems recover content from the source signal without an intermediate transcript. E2E-DSR~\cite{wang2020e2edsr} learns linguistic features through distillation from a TTS text encoder, while Unit-DSR~\cite{wang2024unitdsr} normalizes discrete speech units before resynthesis. ASA-DSR~\cite{wang2022asadsr} addresses speaker preservation through adversarial adaptation, and AVHu-DSR~\cite{chen2024avhubert} and CoLM-DSR~\cite{colmdsr2024} use visual cues to aid content recovery. EA-VAE~\cite{eavae} and DiffDSR~\cite{chen2025diffdsr} explore variational and diffusion-based generators, respectively. These studies evaluate each representation with a particular generator. CP-DSR uses a common interface across pre-trained TTS backbones: CTC alignments guide the pooling of continuous speech features, preserving acoustic cues while reducing the influence of atypical source duration. Each backbone can then generate speech with its own learned timing and prosody.

\subsection{Pre-trained Token-Based TTS Models}

Pre-trained token-based TTS models offer a way to synthesize typical speech once the intended content is available. Their generation mechanisms differ: VALL-E~\cite{wang2023valle} models neural codec tokens, GPT-SoVITS~\cite{gptsovits} predicts semantic tokens for a SoVITS decoder, and CosyVoice2~\cite{du2024cosyvoice2} couples supervised semantic tokens with a flow-matching decoder. Through large-scale pre-training, these models learn how speech sounds are articulated and timed. The challenge for DSR lies on the input side: the intended words must be inferred from impaired speech, and committing to a transcript can discard useful acoustic evidence. We therefore investigate a continuous conditioning interface that can supply content to different backbones while retaining their native generation mechanisms.

\subsection{Connecting Speech to Autoregressive Decoders}

A single linguistic unit can span many acoustic frames, particularly when a sound is prolonged. Connectionist temporal classification (CTC)~\cite{graves2006ctc} provides monotonic alignments for pooling these frames. Speech-LLaMA~\cite{wu2023decoderonly} uses CTC compression to shorten the input to a decoder-only language model, and CJST~\cite{cjst2024} studies its use in joint speech and text training for ASR. Continuous integrate-and-fire (CIF)~\cite{dong2020cif} instead locates boundaries by accumulating learned frame weights. For DSR, we use CTC-guided pooling to retain acoustic cues for synthesis while reducing sensitivity to source duration.

\subsection{Sequence-Level Optimization for Speech Generation}

Utterance-level feedback can capture word errors that token-level training does not directly penalize. Align-SLM~\cite{lin2025align} uses preference pairs to improve semantic coherence, while other TTS systems use direct preference optimization to improve intelligibility~\cite{rafailov2023direct,zhang2025advancing}. CosyVoice3~\cite{du2025cosyvoice} uses a differentiable ASR-like reward, and F5R-TTS~\cite{chen2025f5,sun2025f5r} applies group relative policy optimization (GRPO) to flow-matching TTS with WER and speaker-similarity rewards. In DSR, the intended words must be recovered from impaired speech. To our knowledge, this is the first use of GRPO~\cite{shao2024deepseekmath} to refine a speech generator for dysarthric speech reconstruction. We reward sampled reconstructions whose ASR transcripts more closely match the speaker's intended words.
% =========================================================================
\section{Method}
% =========================================================================
\label{sec:method}

\subsection{Overview: Reconstructing Speech along Three Dimensions}
\label{sec:overview}

\begin{figure}[!htbp]
\centering
\includegraphics[width=0.95\textwidth]{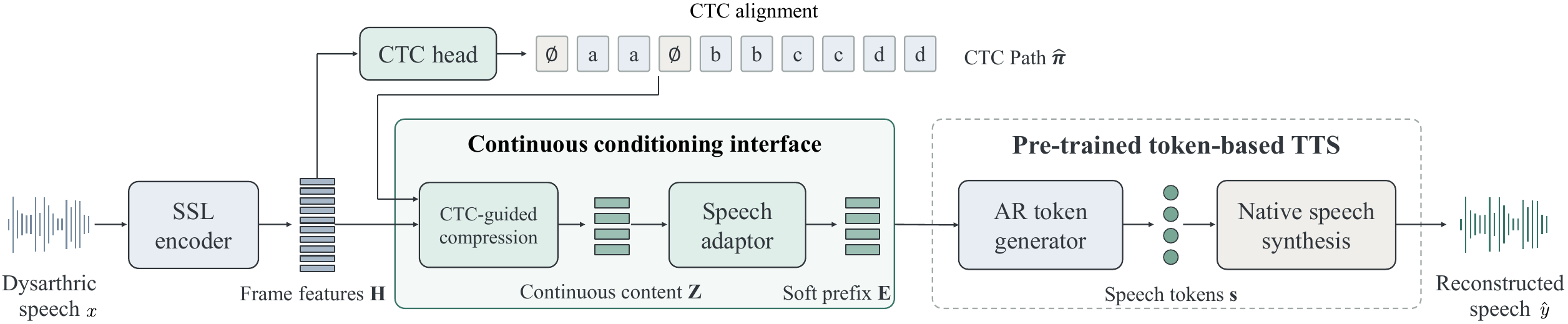}
\caption{Overview of CP-DSR. An SSL encoder extracts frame features $\mathbf{H}$. The greedy CTC path $\hat{\boldsymbol{\pi}}$ guides compression by mean pooling within each non-blank run into continuous content $\mathbf{Z}$, which a speech adaptor maps to a soft prefix $\mathbf{E}$. A pre-trained token-based TTS backbone generates speech tokens $\mathbf{s}$ and reconstructs the waveform $\hat{y}$ using its native synthesis components. CTC labels illustrate alignment and do not replace the continuous features. Backbone-specific side inputs are omitted.}
\label{fig:overview}
\end{figure}

Fig.~\ref{fig:overview} illustrates the CP-DSR framework. Given a dysarthric waveform $x$, an SSL encoder extracts frame features $\mathbf{H}$. The greedy CTC path $\hat{\boldsymbol{\pi}}$ guides compression: mean pooling over each non-blank run produces one vector in the continuous content sequence $\mathbf{Z}$. A speech adaptor maps $\mathbf{Z}$ to a soft prefix $\mathbf{E}$ of the same length. Conditioned on $\mathbf{E}$, the autoregressive (AR) generator predicts speech tokens $\mathbf{s}$, which the backbone's native synthesis components convert into the reconstructed waveform $\hat{y}$. This design addresses three aspects of DSR:

\begin{itemize}
\item \textbf{Pronunciation --- restore.} CTC alignments provide linguistic anchors for extracting content-relevant features from distorted speech. By retaining continuous encoder representations rather than replacing them with discrete linguistic labels, the interface preserves potentially useful acoustic evidence for recovering the intended content.

\item \textbf{Duration --- normalize.} CTC-guided compression aggregates each consecutive non-blank CTC run into a single vector, regardless of its original duration. This removes explicit frame-level duration information from the interface, reducing the direct propagation of abnormal temporal patterns and allowing the generator to reconstruct more natural timing.

\item \textbf{Prosody --- regenerate.} Rather than explicitly transferring the input's prosodic patterns, the framework leverages the pre-trained TTS backbone to regenerate rhythm and intonation from its learned speech priors, while the continuous conditioning representations may retain residual acoustic cues.
\end{itemize}

Importantly, the compressed representations are not assumed to be purely linguistic or entirely free of pathological characteristics. Instead, CP-DSR combines linguistically guided compression with pre-trained speech generation to reduce the influence of impaired temporal patterns while preserving useful source-speech evidence.

\subsection{CTC-Guided Content Extraction}
\label{sec:frontend}

Let $x$ denote an input utterance and $\mathrm{Text}_{\mathrm{ref}}$ its ground-truth transcript, available during training. The frontend target $\mathbf{u}=(u_1,\ldots,u_L)$ comprises linguistic units derived from this transcript. An SSL encoder produces the frame-level representations

\begin{equation}
\mathbf{H}
=
[\mathbf{h}_1,\mathbf{h}_2,\ldots,\mathbf{h}_T],
\qquad
\mathbf{h}_t \in \mathbb{R}^{d_e}.
\label{eq:ssl_features}
\end{equation}
where $T$ denotes the number of input speech frames and $d_e$ is the encoder feature dimension. 

A linear CTC head estimates a posterior distribution over the label vocabulary $\mathcal{V}$ augmented with the blank symbol $\varnothing$. Given the target sequence $\mathbf{u}$, CTC~\cite{graves2006ctc} marginalizes over all frame-level paths that collapse to $\mathbf{u}$:

\begin{equation}
p_{\mathrm{CTC}}(\mathbf{u}\mid x)
=
\sum_{\boldsymbol{\pi}
\in \mathcal{B}^{-1}(\mathbf{u})}
\prod_{t=1}^{T}
p(\pi_t\mid\mathbf{h}_t).
\label{eq:ctc_probability}
\end{equation}

Here, $\boldsymbol{\pi}=(\pi_1,\ldots,\pi_T)$ denotes a frame-level CTC path, and $\mathcal{B}$ is the CTC collapse operator that first merges consecutive repeated labels and then removes blank symbols. Accordingly, $\mathcal{B}^{-1}(\mathbf{u})$ denotes the set of all frame-level paths that collapse to the target sequence $\mathbf{u}$. The SSL encoder and CTC head are optimized using the negative log-likelihood:

\begin{equation}
\mathcal{L}_{\mathrm{CTC}}^{\mathrm{front}}
=
-\log p_{\mathrm{CTC}}(\mathbf{u}\mid x).
\label{eq:frontend_ctc_loss}
\end{equation}

The vocabulary is selected according to the linguistic representation
used by each TTS backbone. We use characters for text-oriented
backbones and phonemes for phoneme-oriented backbones.

During backbone adaptation and inference, the greedy CTC path is obtained by selecting the
highest-probability label at each frame:

\begin{equation}
\hat{\pi}_t
=
\underset{
v\in\mathcal{V}\cup\{\varnothing\}
}{\arg\max}
\;p(v\mid\mathbf{h}_t),
\qquad
t=1,\ldots,T.
\label{eq:greedy_ctc_path}
\end{equation}

% The figure abbreviates the greedy path $\hat{\boldsymbol{\pi}}$ as $\pi$. Its phoneme labels are illustrative; character-based backbones use the same compression rule with character labels.

The labels in Fig.~\ref{fig:overview} illustrate the greedy CTC path $\hat{\boldsymbol{\pi}}$. The same compression rule applies to character and phoneme labels.

\textbf{CTC-guided frame compression.}
We divide the greedy CTC path into consecutive runs of identical non-blank labels. Runs separated by blanks remain distinct, even if they share the same label. Let $b_i$ and $d_i$ denote the start and end frame indices of the $i$-th run. We discard blank-aligned frames and average the encoder features within each run:

\begin{equation}
\mathbf{z}_i
= \operatorname{Mean}\left(\mathbf{h}_{b_i},\ldots,\mathbf{h}_{d_i}\right).
\label{eq:run_pooling}
\end{equation}

The CTC path determines the pooling boundaries, while the pooled vectors retain continuous speech features rather than discrete labels. The complete compressed feature sequence is defined as

\begin{equation}
\mathbf{Z}
=
[\mathbf{z}_1,\mathbf{z}_2,\ldots,\mathbf{z}_N],
\qquad
N \leq T.
\label{eq:compressed_sequence}
\end{equation}

Here, $N$ denotes the number of retained non-blank CTC runs after compression. The compressed sequence $\mathbf{Z}$ has three properties that make it suitable as a DSR interface. First, it is content-anchored, because each vector is derived from a segment identified by the CTC alignment. Second, it remains continuous: the encoder features, rather than their decoded labels, are passed to the generator. These features may retain residual acoustic evidence beyond the selected labels, although the hard alignment does not preserve the full CTC posterior distribution. Third, it is duration-normalized: variations in the number of frames assigned to a CTC run do not affect the length of its compressed representation. Consequently, an abnormally prolonged realization is reduced to a single content vector before speech generation.

\subsection{Adapting a Pre-trained Token-Based TTS Backbone}
\label{sec:backbone}

The generative component is instantiated with a pre-trained token-based TTS backbone, comprising an autoregressive (AR) speech-token generator $p_\theta$ and an acoustic decoder that converts the generated tokens into a waveform. Depending on the backbone, the acoustic decoder may be a neural codec decoder or a vocoder.

A speech adaptor comprising a linear projection and a small Transformer maps the compressed content sequence $\mathbf{Z}$ into the backbone's embedding space. The resulting soft prefix $\mathbf{E}$ replaces the text-conditioning sequence at the input to the AR generator.

We explicitly distinguish the compressed content sequence from the adapted soft prefix:
\begin{equation}
\mathbf{E}=\operatorname{Adaptor}(\mathbf{Z})=[\mathbf{e}_1,\ldots,\mathbf{e}_N],
\qquad \mathbf{e}_n\in\mathbb{R}^{d_b},
\label{eq:soft_prefix}
\end{equation}
where $d_b$ is the backbone embedding dimension. The adaptor preserves sequence length: $N$ content vectors produce $N$ prefix vectors, with the Transformer contextualizing the vectors across positions. The prefix consists of continuous embeddings rather than discrete text tokens. Conditioned on this prefix, the backbone generates the discrete speech-token sequence $\mathbf{s}=(s_1,\ldots,s_M)$ according to

\begin{equation}
p_\theta(\mathbf{s}\mid\mathbf{E}) = \prod_{m=1}^{M} p_\theta\left(s_m \,\middle|\, s_{<m}, \mathbf{E}\right),
\label{eq:token_generation}
\end{equation}

Here, $M$ denotes the number of generated speech tokens, which need not equal the length $N$ of the conditioning prefix. Unlike an ASR--TTS cascade, the proposed framework does not produce an intermediate text hypothesis. Finally, the acoustic decoder converts the generated tokens into $\hat{y}$ using the backbone's native token-to-waveform components and speaker conditioning where supported.

\textbf{Pseudo-target speech.} Dysarthric corpora generally lack parallel recordings of the same linguistic content produced with clear articulation. We therefore use Piper~\cite{piper} to synthesize pseudo-target waveforms from ground-truth transcripts, using a fixed reference voice for all utterances. This choice is motivated by our experiments, in which Piper outperformed the other evaluated TTS systems on very short utterances, particularly isolated words. This advantage is especially relevant to our datasets: TORGO includes many isolated-word recordings, while UASpeech consists entirely of isolated words. Each backbone's speech tokenizer then converts the synthesized waveform into a discrete target sequence $\mathbf{s}^{\ast}$ for supervised adaptation. Using a single reference voice provides a consistent acoustic target and reduces speaker variability during content learning.

The fixed target voice does not necessarily determine the timbre of the reconstructed speech. As discussed above, different TTS backbones may support speaker conditioning through speaker embeddings, reference utterances, or acoustic prompts. However, the degree of content--timbre disentanglement varies across architectures, particularly when the predicted codec tokens retain speaker information. We therefore focus primarily on linguistic-content reconstruction and leave more reliable preservation of patient-specific timbre to future work.

\textbf{Auxiliary generation-side CTC loss.}
To keep the generated tokens faithful to the input content, we attach an auxiliary CTC head to the AR backbone's hidden states over the speech-token region. The head predicts the backbone-dependent linguistic target sequence $\mathbf{u}$ defined in Sec.~\ref{sec:frontend}, using character-level targets for CosyVoice2 and Qwen3-TTS and phoneme-level targets for GPT-SoVITS and VALL-E:
\begin{equation}
\mathcal{L} \;=\;
\underbrace{-\log p_\theta(\mathbf{s}^\ast \mid \mathbf{E})}_{\mathcal{L}_{\mathrm{tok}}}
\;+\;
\lambda \,
\underbrace{\mathcal{L}_{\mathrm{CTC}}\!\left(g(\mathbf{h}^{\mathrm{dec}}),\, \mathbf{u}\right)}_{\mathcal{L}_{\mathrm{gen\text{-}ctc}}},
\label{eq:stage2loss}
\end{equation}
where $\mathbf{h}^{\mathrm{dec}}$ are the decoder hidden states at speech-token positions and $g$ is the auxiliary head. This training-only head is shown in Stage~2 of Fig.~\ref{fig:training_pipeline}. Unlike the frontend CTC objective, which supervises the speech encoder, the generation-side CTC objective supervises the hidden representations of the speech-token generator. This additional content signal regularizes what the generator produces without constraining the input interface to a discrete text hypothesis.

\textbf{Backbone adaptation.}
For all backbones, the soft prefix conditions the AR speech-token generator, while the frontend and pre-trained waveform synthesis components remain frozen. Stage~2 jointly trains the speech adaptor, generation-side CTC head, and selected generator parameters.

\emph{CosyVoice2}~\cite{du2024cosyvoice2} generates semantic speech tokens using a LoRA-adapted language model, followed by the frozen flow-matching decoder and HiFT vocoder with reference-derived speaker conditioning.

\emph{Qwen3-TTS}~\cite{hu2026qwen3} uses the soft-prefix-conditioned Talker to predict the first codec codebook and its Code Predictor to complete the remaining codebooks, followed by the native codec decoder. It retains speaker-embedding conditioning; both prediction modules
use LoRA in Stage~2, whereas Stage~3 updates only the Talker adapters. 

\emph{GPT-SoVITS}~\cite{gptsovits} fully fine-tunes its GPT generator to predict HuBERT-derived semantic tokens without a semantic prompt. The frozen SoVITS decoder additionally receives CTC-predicted phonemes and a reference spectrogram.

\emph{VALL-E}~\cite{wang2023valle} uses the SpeechTokenizer-based implementation: the fully fine-tuned AR model predicts the first codebook, and the frozen NAR model completes the remaining codebooks before codec decoding. Acoustic prompting is omitted from the AR model but retained in the NAR model, which receives no soft prefix.

\subsection{ASR-Guided GRPO Refinement}
\label{sec:grpo}

Supervised adaptation optimizes teacher-forced speech-token likelihood but does not directly optimize the intelligibility of free-running generation. We therefore introduce an optional final stage based on group relative policy optimization (GRPO)~\cite{shao2024deepseekmath}. For each training utterance, we sample $K$ candidate token sequences $\{\mathbf{s}^{(k)}\}_{k=1}^{K}$ from the current policy conditioned on the same prefix $\mathbf{E}$, decode each sequence into $\hat{y}^{(k)}$, and transcribe it using a frozen ASR model. The reference $\mathrm{Text}_{\mathrm{ref}}$ is the ground-truth transcript of the input utterance, not a frontend CTC prediction. The reward for candidate $k$ is

\begin{equation}
r_k
=
-\operatorname{Err}
\left(
\operatorname{ASR}\left(\hat{y}^{(k)}\right),
\mathrm{Text}_{\mathrm{ref}}
\right).
\label{eq:wer_reward}
\end{equation}

For TORGO, $\operatorname{Err}$ denotes WER. For CDSD, both transcripts are converted to pinyin before computing the sequence error rate. A lower error rate yields a higher reward. The group-relative advantage is obtained by normalizing the rewards within the candidates sampled for the same utterance:

\begin{equation}
A_k
=
\frac{
r_k-\operatorname{mean}(r_{1:K})
}{
\operatorname{std}(r_{1:K})+\epsilon
}.
\label{eq:grpo_advantage}
\end{equation}

The resulting advantage replaces the learned critic used in conventional actor--critic optimization. The group-relative policy-gradient objective is

\begin{equation}
\mathcal{L}_{\mathrm{GRPO}}
=
-\frac{1}{K}
\sum_{k=1}^{K}
A_k
\sum_{m=1}^{M_k}
\log p_{\theta}
\left(
s_m^{(k)}
\,\middle|\,
s_{<m}^{(k)},
\mathbf{E}
\right).
\label{eq:grpo_loss}
\end{equation}

During this stage, only the trainable parameters of the AR speech-token generator are updated according to the backbone-specific adaptation strategy described above. These parameters may correspond to LoRA modules or the full AR generator, while the SSL encoder, speech adaptor, CTC heads, and waveform decoder remain frozen. Groups with no reward variance produce zero advantages and therefore contribute no gradient. 
% No learned critic or KL penalty is used. GRPO is applied only during training and introduces no additional computation at inference time.

\section{Experimental Setup}
\label{sec:setup}

We evaluate CP-DSR across TTS backbones, speakers, and languages, and examine the contributions of its conditioning interface and training objectives. This section describes the datasets and evaluation protocols, the three-stage training procedure and implementation details, the comparison systems, and the evaluation metrics.

\subsection{Datasets and Evaluation Protocols}
\label{sec:datasets}

Table~\ref{tab:dataset_protocols} summarizes the evaluation settings. Within each reproduced comparison, all systems use the same data partition and evaluation pipeline. Test utterances are excluded from pseudo-target generation and all optimization stages.

\begin{table}[!htbp]
\caption{Summary of the datasets and evaluation protocols. ``Seen'' indicates that the test speakers are represented in the training set, whereas ``Unseen'' indicates speaker-independent evaluation.}
\label{tab:dataset_protocols}
\centering
\small
\setlength{\tabcolsep}{5pt}
\begin{adjustbox}{max width=\linewidth}
\begin{tabular}{@{}llp{2.5cm}p{3.8cm}ll@{}}
\toprule
Dataset &
Language &
Speech material &
Evaluation protocol &
Test speakers &
Comparison type \\
\midrule
TORGO &
English &
Words \& sentences &
Text-disjoint split &
Seen &
Reproduced \\

TORGO &
English &
Words \& sentences &
LOSO &
Unseen &
Reproduced \\

UASpeech &
English &
Isolated words &
B1/B3 training, B2 test &
Seen &
Literature-reported \\

CDSD &
Mandarin &
Read speech &
Speaker-dependent 8:1:1 split &
Seen &
Reproduced \\
\bottomrule
\end{tabular}
\end{adjustbox}
\end{table}

\textbf{TORGO}~\cite{rudzicz2012torgo} contains approximately 23 hours of English recordings from eight dysarthric and seven control speakers, including isolated words, non-words, and sentences. The main experiment uses a \emph{text-disjoint, speaker-dependent} split: test speakers appear in training, but their test texts do not. The test set covers mild, moderate, and severe dysarthria. To assess unseen-speaker generalization, a separate \emph{leave-one-speaker-out} (LOSO) evaluation holds out F01, M01, M02, and M04 in turn. Each held-out speaker is excluded from pseudo-target generation and all three training stages.

\textbf{CDSD}~\cite{wang2023cdsd} tests applicability to Mandarin. Following its original protocol, we evaluate seven Part~B speakers (01, 04, 06, 08, 09, 12, and 20) with a speaker-dependent 8:1:1 training/development/test split. Recording instances are disjoint, but this protocol does not impose TORGO's text-disjoint constraint. Models are trained or adapted separately on CDSD.

\textbf{UASpeech}~\cite{kim2008uaspeech} provides an isolated-word benchmark. Following prior DSR studies~\cite{wang2024unitdsr}, we train or adapt on blocks B1 and B3, test on B2, and report results for F02, F04, M05, and M07. Test speakers appear in the training blocks. Unlike the reproduced TORGO and CDSD comparisons, UASpeech baselines are literature-reported.

\subsection{Training Pipeline and Implementation Details}
\label{sec:pipeline}

\begin{figure}[!htbp]
\centering
\includegraphics[width=0.98\textwidth]{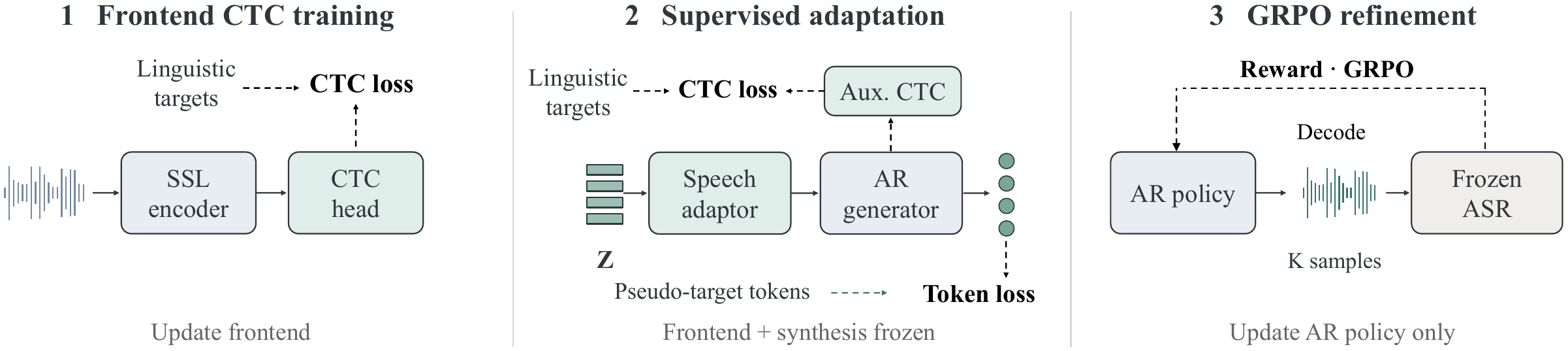}
\caption{Three-stage training of CP-DSR. Stage~1 adapts the SSL encoder and frontend CTC head. Stage~2 trains the speech adaptor, auxiliary CTC head, and selected generator parameters using speech-token and generation-side CTC losses, while freezing the frontend and waveform synthesis components. Stage~3 uses frozen-ASR rewards to refine only the AR policy. Decoding uses the backbone's native synthesis components. Dashed arrows indicate supervision or policy feedback.}
\label{fig:training_pipeline}
\end{figure}

Fig.~\ref{fig:training_pipeline} summarizes the three stages: frontend learning, supervised generation, and sequence-level refinement. English Stages~1 and~2 combine LibriTTS-clean~\cite{zen2019libritts} with the target corpus's training partition; Mandarin uses CDSD alone. Stage~3 uses only the target corpus's training partition.

\textbf{Stage 1: Frontend training.}
We fine-tune the SSL encoder and CTC head using source speech and ground-truth transcripts. For English, we initialize the frontend from WavLM-large~\cite{chen2022wavlm}, using character-level targets for Qwen3-TTS and CosyVoice2 and phoneme-level targets for GPT-SoVITS and VALL-E. For Mandarin, we initialize the frontend from \texttt{kehanlu/mandarin-wav2vec2-aishell1}~\cite{lu2023context} with character-level supervision. The selected frontend checkpoints are then used in subsequent training stages.

\textbf{Stage 2: Supervised generation.}
With the frontend and waveform synthesis components frozen, we train the speech adaptor, generation-side CTC head, and selected generator parameters using pseudo-target speech tokens. In Eq.~\eqref{eq:stage2loss}, the token loss has unit weight and the CTC coefficient increases linearly from 0 to 0.3 over the first 1000 updates. English Qwen3-TTS and CosyVoice2 use LoRA with $r=2$, $\alpha=8$; Mandarin CosyVoice2 uses $r=8$, $\alpha=16$. Qwen3-TTS applies LoRA to attention projections in both the Talker and Code Predictor. GPT-SoVITS and VALL-E fully fine-tune their AR generators.

\textbf{Stage 3: ASR-guided GRPO refinement.}
Starting from the Stage~2 checkpoint, we update only the AR generator, using LoRA for Qwen3-TTS and CosyVoice2 and full-parameter updates for GPT-SoVITS and VALL-E. All other components remain frozen, including Qwen3-TTS's Code Predictor and VALL-E's NAR model. Each utterance yields $K=4$ samples with temperature 0.8, top-$p$ 0.95, and top-$k$ 25. TORGO refinement uses utterances with at most four reference words and Whisper-small WER rewards. CDSD uses a frozen WeNetSpeech ASR model and pinyin-error rewards. Both configurations use a learning rate of $10^{-6}$.

\subsection{Comparison Systems}
\label{sec:comparison_systems}

To compare DSR paradigms, we reproduce ASR--TTS, unit-based, and flow-matching systems. The unit-based and flow-matching systems use the same Piper-generated pseudo-target waveforms as CP-DSR in the main comparison.

\textbf{ASR--TTS} combines Whisper-medium with Piper~\cite{piper}, matching our pseudo-target synthesizer. We evaluate zero-shot recognition and fine-tuning on the corresponding training data.

\textbf{Unit-based DSR} adapts an open-source accent-normalization system because an official Unit-DSR~\cite{wang2024unitdsr} implementation is unavailable. We initialize from its pre-trained checkpoint and train on the same data as CP-DSR.

\textbf{Flow-matching DSR} follows Das et al.~\cite{das25b_interspeech}, conditioning a non-autoregressive conditional flow-matching model on collapsed WavLM units. Our implementation uses an F5-TTS-based diffusion Transformer to predict mel-spectrograms and BigVGAN for waveform synthesis.

\textbf{CP-DSR variants} use Qwen3-TTS~\cite{hu2026qwen3}, GPT-SoVITS~\cite{gptsovits}, VALL-E~\cite{wang2023valle}, and CosyVoice2~\cite{du2024cosyvoice2}, with the adaptations described in Sec.~\ref{sec:backbone}. Main comparisons use GRPO-refined models; ablations separately report supervised Stage~2 results.

\textbf{UASpeech literature baselines} comprise ASR--TTS, E2E-DSR~\cite{wang2020e2edsr}, ASA-DSR~\cite{wang2022asadsr}, Unit-DSR~\cite{wang2024unitdsr}, and EA-VAE~\cite{eavae}. Their published results, marked $^{\dagger}$, provide benchmark context rather than a fully controlled comparison.

\begin{table}[!htbp]
\caption{WER ($\downarrow$) on the TORGO text-disjoint, speaker-dependent test set. ASR--TTS baselines use Whisper-medium and Piper. Bold and underlined values denote the best and second-best reconstruction results, respectively, including ties.}
\label{tab:torgo_heldout}
\centering
\small
\setlength{\tabcolsep}{4pt}
\renewcommand{\arraystretch}{1.08}
\begin{adjustbox}{max width=\linewidth}
\begin{tabular}{@{}lcccc@{}}
\toprule
Method & Mild  & Moderate  & Severe  & Overall  \\
\midrule

\multicolumn{5}{l}{\emph{Reference}} \\
Original dysarthric speech
& 0.1866 & 0.3137 & 1.0074 & 0.5726 \\

\midrule
\multicolumn{5}{l}{\emph{Comparison systems}} \\
Zero-shot ASR--TTS
& 0.2500 & 0.3882 & 0.8861 & 0.5599 \\

Fine-tuned ASR--TTS
& 0.2394 & \underline{0.2588} & 0.6139 & 0.4051 \\

Unit-based DSR
& 0.3099 & 0.5020 & 0.7698 & 0.5589 \\

Flow-matching DSR
& 0.4683 & 0.7020 & 0.9332 & 0.7306 \\

\midrule
\multicolumn{5}{l}{\emph{CP-DSR with different TTS backbones}} \\

CP-DSR (Qwen3-TTS)
& 0.2218 & 0.3255 & 0.4653 & 0.3542 \\

CP-DSR (GPT-SoVITS)
& 0.2641 & 0.3451 & 0.5223 & 0.3966 \\

CP-DSR (VALL-E)
& \textbf{0.1620} & \textbf{0.2392}
& \underline{0.4629} & \underline{0.3118} \\

CP-DSR (CosyVoice2)
& \underline{0.1901} & \underline{0.2588}
& \textbf{0.4134} & \textbf{0.3043} \\

\bottomrule
\end{tabular}
\end{adjustbox}
\end{table}

\subsection{Evaluation Metrics}
\label{sec:metrics}

\textbf{Content accuracy.}
TORGO WER uses a fixed Whisper-medium evaluator, with lowercase, punctuation-stripped reference and hypothesis texts. We report overall and severity-specific WER for the main split. For LOSO, macro WER averages speaker-level WERs; micro WER divides total word errors by total reference words. UASpeech uses Jasper~\cite{li2019jasper} with greedy decoding and exact-match word scoring, averaging WER over the four speakers. CDSD uses CER from a fixed U2++ Conformer~\cite{wu2021u2pp} pre-trained on WenetSpeech~\cite{zhang2022wenetspeech}, avoiding Mandarin word-segmentation dependence.

\textbf{Complementary metrics.}
To assess phonetic accuracy, predicted quality, and speaker similarity, we measure PER, UTMOS, and SS on the TORGO text-disjoint test set. PER compares the outputs of a frozen \texttt{facebook/wav2vec2-lv-60-espeak-cv-ft} recognizer~\cite{xu2022phoneme} with phonemized references, aggregating edit distance over reference phonemes. UTMOS uses \texttt{utmos22\_strong}~\cite{saeki2022utmos}; SS is the cosine similarity between reconstructed- and source-speech embeddings from a frozen WavLM-large model with an ECAPA-TDNN backend~\cite{chen2022wavlm,desplanques2020ecapa}. UTMOS and SS are averaged over utterances. We evaluate both fixed-voice Piper cascades and patient-voice configurations; Sec.~\suppref{sup:sec:complementary} of the supplemental material specifies their conditioning and synthesis targets.

\textbf{Human evaluation.}
To assess intelligibility and naturalness directly, six listeners evaluate nine utterances each from TORGO and CDSD. Six systems comprise original speech, zero-shot and fine-tuned Piper cascades, unit-based DSR, flow-matching DSR, and CP-DSR (CosyVoice2). Identities are concealed. Listeners transcribe without reference texts; questionnaire assignment prevents any listener from hearing multiple versions of a test utterance before transcription. Each utterance--system pair receives one transcription. A separate task ranks all six versions from 1 (most natural) to 6 (least natural), yielding 54 rankings per system and dataset. We report human WER/CER and mean naturalness ranks; Sec.~\suppref{sup:sec:listening} and Fig.~\suppref{fig:human_evaluation} of the supplemental material provide the full procedure and rank distributions.

\begin{table}[!htbp]
\caption{Complementary metrics on TORGO. FT denotes fine-tuned Whisper-medium. ASR--TTS uses Piper or patient-conditioned CosyVoice2 for synthesis, whereas flow-matching DSR uses them to generate training pseudo-targets. CP-DSR includes GRPO. Bold indicates the best result.}

\label{tab:torgo_complementary}
\centering\small
\setlength{\tabcolsep}{4pt}
\begin{adjustbox}{max width=\linewidth}
\begin{tabular}{@{}lccc@{}}
\toprule
Method & PER $\downarrow$ & UTMOS $\uparrow$ & SS $\uparrow$ \\
\midrule
Original speech & 0.5059 & 2.3784 & $1.0000^{\ast}$ \\
FT ASR--TTS (Piper) & 0.3147 & \best{3.9584} & 0.0153 \\
FT ASR--TTS (patient) & 0.7047 & 2.7110 & \best{0.2964} \\
Unit-based DSR & 0.4388 & 3.2747 & 0.1842 \\
Flow-matching DSR (Piper) & 0.5991 & 3.3584 & 0.0281 \\
Flow-matching DSR (patient) & 0.9068 & 1.9059 & 0.1901 \\
CP-DSR (CosyVoice2) & \best{0.2326} & 3.7503 & 0.1972 \\
\bottomrule
\multicolumn{4}{@{}l}{\footnotesize $^{\ast}$Self-comparison; excluded from ranking.}
\end{tabular}
\end{adjustbox}
\end{table}

\section{Results and Analysis}
\label{sec:results}

We first evaluate reconstruction performance on TORGO, followed by generalization to unseen speakers and evaluation on other corpora. We then analyze the conditioning interface and compression behavior, followed by separate ablations of the Stage~2 and Stage~3 training objectives. Finally, human evaluation assesses intelligibility and naturalness. Unless stated otherwise, CP-DSR results include GRPO. The supplemental material provides additional breakdowns and analyses, including consonant-class results in Fig.~\suppref{fig:phoneme_error_analysis}.

\begin{table}[!htbp]
\caption{WER ($\downarrow$) on TORGO under speaker-independent LOSO. Macro averages speaker-level WERs; micro aggregates word errors across speakers. Bold and underlined values denote the best and second-best reconstruction results.}
\label{tab:torgo_loso}
\centering
\footnotesize
\setlength{\tabcolsep}{2pt}
\renewcommand{\arraystretch}{1.08}
\begin{adjustbox}{max width=\linewidth}
\begin{tabular}{@{}lcccccc@{}}
\toprule
Method & F01 & M01 & M02 & M04 & Macro & Micro \\
\midrule
Original speech
& 0.8050 & 0.8368 & 0.8603 & 1.2232 & 0.9313 & 0.9355 \\
Zero-shot ASR--TTS
& 0.8191 & 0.8629 & 0.8741 & 1.2333 & 0.9474 & 0.9524 \\
Fine-tuned ASR--TTS
& 0.5496 & \underline{0.4527} & \textbf{0.4381}
& 0.7174 & 0.5395 & 0.5219 \\
Unit-based DSR
& 0.5780 & 0.6391 & 0.5312 & 0.7275 & 0.6190 & 0.6186 \\
Flow-matching DSR
& 0.8936 & 1.0283 & 1.0169 & 1.1609 & 1.0249 & 1.0434 \\
\midrule
\multicolumn{7}{@{}l}{\emph{CP-DSR}} \\
Qwen3-TTS
& 0.5638 & 0.4831 & 0.5411
& \underline{0.6087} & 0.5492 & 0.5410 \\
GPT-SoVITS
& 0.5473 & 0.5198 & 0.5386 & 0.6971 & 0.5757 & 0.5719 \\
VALL-E
& \underline{0.5426} & 0.4530 & \underline{0.4776}
& 0.6531 & \underline{0.5316} & \underline{0.5188} \\
CosyVoice2
& \textbf{0.5319} & \textbf{0.4320} & 0.4857
& \textbf{0.5971} & \textbf{0.5117} & \textbf{0.5000} \\
\bottomrule
\end{tabular}
\end{adjustbox}
\end{table}

\subsection{Reconstruction Performance on TORGO}
\label{sec:torgo_results}

To assess reconstruction quality and compatibility across TTS backbones, we compare four CP-DSR variants with the reproduced systems under the TORGO text-disjoint, speaker-dependent protocol (Table~\ref{tab:torgo_heldout}). All four variants achieve lower overall WER than every comparison system. CosyVoice2 achieves the lowest WER of 0.3043, a 24.9\% relative reduction from the strongest baseline, fine-tuned ASR--TTS (0.4051), and a 46.9\% reduction from the original speech.

Performance varies with severity. CosyVoice2 achieves the lowest WER on severe speech, reducing source WER from 1.0074 to 0.4134. VALL-E performs best on mild and moderate speech and ranks second overall at 0.3118. Both unit-based and flow-matching DSR increase WER for mild and moderate speech relative to the source, illustrating the difficulty of preserving already intelligible content during reconstruction.

To examine performance beyond word accuracy, Table~\ref{tab:torgo_complementary} reports complementary metrics for representative configurations; the full comparison appears in Table~\suppref{sup:tab:torgo_complementary} of the supplemental material. CosyVoice2 achieves the lowest PER of 0.2326, a 26.1\% relative reduction from fine-tuned ASR--TTS with Piper. It also achieves the highest UTMOS and SS among non-cascaded systems. Piper cascades yield higher UTMOS but little speaker similarity, whereas patient-conditioned cascades yield higher SS but substantially worse PER. Thus, CP-DSR (CosyVoice2) offers a favorable balance while retaining content accuracy as its main advantage.

\begin{table}[!htbp]
\caption{CER ($\downarrow$) on CDSD under the speaker-dependent protocol. Columns 01--20 denote speaker IDs. Bold and underlined values indicate the best and second-best reconstruction results, respectively. Reference rows are excluded from ranking.}
\label{tab:cdsd_results}
\centering
\small
\setlength{\tabcolsep}{6pt}
\renewcommand{\arraystretch}{1.08}
\begin{adjustbox}{max width=\linewidth}
\begin{tabular}{@{}lcccccccc@{}}
\toprule
Method & 01 & 04 & 06 & 08 & 09 & 12 & 20 & Overall \\
\midrule
Piper pseudo-target
& 0.1248 & 0.2026 & 0.2766 & 0.1787
& 0.1898 & 0.1893 & 0.1559 & 0.1812 \\
Original dysarthric speech
& 0.2072 & 0.4920 & 0.9374 & 0.7072
& 0.7008 & 0.4131 & 0.5740 & 0.5449 \\
\midrule
Zero-shot ASR--TTS
& 0.2977 & 0.6591 & 1.1855 & 0.9081
& 0.8679 & 0.5983 & 0.7209 & 0.7132 \\
Fine-tuned ASR--TTS
& \underline{0.2617} & \underline{0.4280} & \underline{0.8419}
& \textbf{0.4591} & \underline{0.5194} & \textbf{0.3517}
& \textbf{0.3122} & \underline{0.4248} \\
Unit-based DSR
& 0.6778 & 0.7907 & 0.9193 & 0.8662
& 0.9013 & 0.8546 & 0.7880 & 0.8279 \\
Flow-matching DSR
& 0.9220 & 0.9827 & 1.0227 & 1.0010
& 1.0042 & 1.0076 & 1.0010 & 0.9897 \\
\midrule
CP-DSR (CosyVoice2)
& \textbf{0.2303} & \textbf{0.4256} & \textbf{0.7222}
& \underline{0.5095} & \textbf{0.4491} & \underline{0.3807}
& \underline{0.3641} & \textbf{0.4188} \\
\bottomrule
\end{tabular}
\end{adjustbox}
\end{table}

\begin{table}[!htbp]
\caption{WER (\%, $\downarrow$) on the UASpeech B2 test set using Jasper with greedy decoding and exact-match word scoring. RR denotes relative WER reduction (\%) from each system's corresponding source row. $^{\dagger}$Literature-reported results. Different source WERs limit direct comparability. Bold indicates the best reconstruction results.}
\label{tab:uaspeech}
\centering
\small
\setlength{\tabcolsep}{4pt}
\renewcommand{\arraystretch}{1.08}
\begin{adjustbox}{max width=\linewidth}
\begin{tabular}{@{}lcccccccccc@{}}
\toprule
\multirow{2}{*}{Method}
& \multicolumn{2}{c}{Overall}
& \multicolumn{2}{c}{F02}
& \multicolumn{2}{c}{F04}
& \multicolumn{2}{c}{M05}
& \multicolumn{2}{c}{M07} \\
\cmidrule(lr){2-3}
\cmidrule(lr){4-5}
\cmidrule(lr){6-7}
\cmidrule(lr){8-9}
\cmidrule(lr){10-11}
& WER & RR & WER & RR & WER & RR & WER & RR & WER & RR \\
\midrule
Source (reported)$^{\dagger}$
& 91.05 & --- & 95.90 & --- & 81.70 & ---
& 91.00 & --- & 95.60 & --- \\
ASR--TTS$^{\dagger}$
& 75.30 & 17.30 & 81.60 & 14.91 & 75.40 & 7.71
& 74.20 & 18.46 & 70.00 & 26.78 \\
E2E-DSR~\cite{wang2020e2edsr}$^{\dagger}$
& 71.05 & 21.97 & 72.00 & 24.92 & 69.30 & 15.18
& 69.80 & 23.30 & 73.10 & 23.54 \\
ASA-DSR~\cite{wang2022asadsr}$^{\dagger}$
& 64.15 & 29.54 & 65.80 & 31.39 & 65.60 & 19.71
& 62.50 & 31.32 & 62.70 & 34.41 \\
Unit-DSR~\cite{wang2024unitdsr}$^{\dagger}$
& 65.08 & 28.52 & 68.30 & 28.78 & 65.50 & 19.83
& 64.40 & 29.23 & 62.10 & 35.04 \\
EA-VAE~\cite{eavae}$^{\dagger}$
& 62.19 & 31.70 & 63.81 & 33.46 & 62.60 & 23.38
& 61.72 & 32.18 & 60.64 & 36.57 \\
\midrule
Source (our measurement)
& 87.75 & --- & 95.30 & --- & 74.10 & ---
& 87.10 & --- & 94.50 & --- \\
CP-DSR (CosyVoice2)
& \textbf{57.38} & \textbf{34.61}
& \textbf{56.40} & \textbf{40.82}
& \textbf{55.90} & \textbf{24.56}
& \textbf{57.90} & \textbf{33.52}
& \textbf{59.30} & \textbf{37.25} \\
\bottomrule
\end{tabular}
\end{adjustbox}
\end{table}

\subsection{Generalization and Cross-Corpus Evaluation}
\label{sec:generalization}

To assess applicability beyond the main TORGO setting, we evaluate unseen speakers, Mandarin speech, and an isolated-word benchmark. These experiments address different conditions and retain their respective evaluation protocols. For CDSD and UASpeech, we use CosyVoice2 based on its strongest aggregate TORGO performance and adapt the model separately on each corpus.

\textbf{Unseen speakers on TORGO.}
\label{sec:torgo_loso_results}
The four-fold LOSO experiment excludes each test speaker from pseudo-target generation and all optimization stages. CP-DSR (CosyVoice2) achieves the lowest macro and micro WERs of 0.5117 and 0.5000 (Table~\ref{tab:torgo_loso}), improving over fine-tuned ASR--TTS by 5.1\% and 4.2\%, respectively. It ranks first for three of the four speakers. CP-DSR (VALL-E) also outperforms the cascade on both aggregate measures, demonstrating the framework's effectiveness on unseen dysarthric speakers.

\begin{table}[!htbp]
\caption{Interface design comparisons using CP-DSR (CosyVoice2) at Stage~2 on TORGO. Bold indicates the best results.}
\label{tab:ablation}
\centering
\setlength{\tabcolsep}{5pt}
\renewcommand{\arraystretch}{1.08}
\begin{adjustbox}{max width=\linewidth}
\begin{tabular*}{\columnwidth}{@{\extracolsep{\fill}}lcc@{}}
\toprule
Setting & WER $\downarrow$ & PER $\downarrow$ \\
\midrule
Full Stage~2 & \textbf{0.3521} & \textbf{0.2844} \\
\midrule
\multicolumn{3}{@{}l}{\emph{Pooling strategy}} \\
Uniform pooling & 0.4592 & 0.3624 \\
\midrule
\multicolumn{3}{@{}l}{\emph{Conditioning representation}} \\
Hard-label conditioning & 0.4072 & 0.2981 \\
Posterior conditioning & 0.4305 & 0.3255 \\
\bottomrule
\end{tabular*}
\end{adjustbox}
\end{table}

\begin{figure}[!htbp]
\centering
\includegraphics[width=\textwidth]{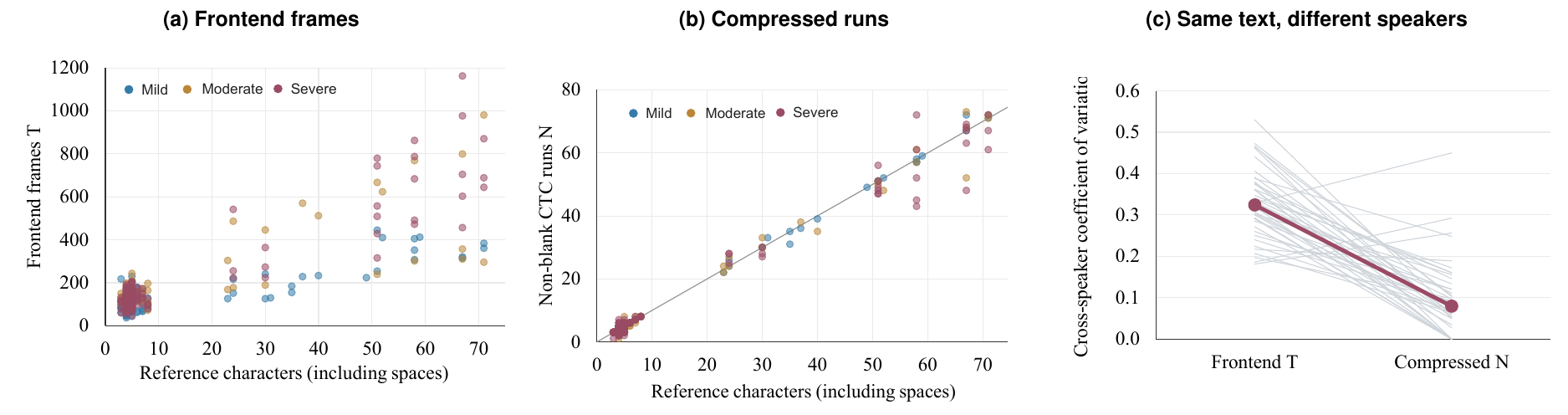}
\caption{CTC-guided compression on TORGO. (a,b) Frame count $T$ and compressed length $N$ versus reference character count. Colors indicate severity; $\rho$ denotes Spearman correlation. (c) Cross-speaker length variation for 40 shared texts. Thin lines represent texts; the thick red line connects the medians before and after compression.}
\label{fig:ctc_duration}
\end{figure}

\textbf{Mandarin reconstruction on CDSD.}
\label{sec:cdsd_results}
To assess applicability to Mandarin, we evaluate CP-DSR using the same speaker-dependent split and CER evaluator as the baselines. As shown in Table~\ref{tab:cdsd_results}, CP-DSR achieves the lowest overall CER of 0.4188, compared with 0.5449 for original speech and 0.4248 for fine-tuned ASR--TTS. It outperforms all reconstruction baselines for four of the seven speakers and improves over the original speech for six speakers. These results demonstrate the effectiveness of CP-DSR in Mandarin dysarthric speech reconstruction, further supporting its applicability across languages.

\textbf{Isolated-word reconstruction on UASpeech.}
\label{sec:uaspeech_results}
To assess isolated-word reconstruction against published benchmarks, we evaluate B2 utterances using Jasper with greedy decoding and exact-match word scoring. Our evaluation yields a source WER of 87.75\%, compared with 91.05\% reported in prior work. We therefore also report relative WER reduction (RR) against each system's own source baseline to account for the different starting WERs.

As shown in Table~\ref{tab:uaspeech}, CP-DSR achieves 57.38\% overall WER, 4.81 percentage points below EA-VAE (62.19\%), the strongest literature-reported system. It also achieves lower WER and higher RR on all four evaluated speakers. Overall RR reaches 34.61\%, with the largest reduction of 40.82\% for F02. These results support the effectiveness of CP-DSR for isolated-word reconstruction within a literature-based benchmark comparison.

% \begin{table}[!htbp]
% \caption{Cross-corpus results ($\downarrow$). CDSD uses a shared evaluation pipeline; UASpeech includes literature-reported results ($^{\dagger}$). Original speech and pseudo-targets are references, excluded from ranking. Bold indicates the best reconstruction result within each corpus.}
% \label{tab:cross_corpus}
% \centering\small
% \setlength{\tabcolsep}{8pt}
% \begin{tabular}{@{}lc@{}}
% \toprule
% \multicolumn{2}{@{}l}{\textbf{CDSD: overall CER}} \\
% \midrule
% Piper pseudo-target & 0.1812 \\
% Original speech & 0.5449 \\
% Zero-shot ASR--TTS & 0.7132 \\
% Fine-tuned ASR--TTS & 0.4248 \\
% Unit-based DSR & 0.8279 \\
% Flow-matching DSR & 0.9897 \\
% CP-DSR (CosyVoice) & \best{0.4188} \\
% \midrule
% \multicolumn{2}{@{}l}{\textbf{UASpeech: overall WER (\%)}} \\
% \midrule
% Source (reported)$^{\dagger}$ & 91.05 \\
% Source (our measurement) & 87.75 \\
% ASR--TTS$^{\dagger}$ & 75.30 \\
% E2E-DSR~\cite{wang2020e2edsr}$^{\dagger}$ & 71.05 \\
% ASA-DSR~\cite{wang2022asadsr}$^{\dagger}$ & 64.15 \\
% Unit-DSR~\cite{wang2024unitdsr}$^{\dagger}$ & 65.08 \\
% EA-VAE~\cite{eavae}$^{\dagger}$ & 62.19 \\
% CP-DSR (CosyVoice) & \best{57.38} \\
% \bottomrule
% \end{tabular}
% \end{table}

\begin{table}[!htbp]
\caption{Training-objective ablations on TORGO (WER $\downarrow$). The generation-side CTC comparison excludes GRPO. Bold indicates the better result, including ties.}
\label{tab:grpo_ablation}
\label{tab:training_ablation}
\centering
\small
\setlength{\tabcolsep}{6pt}
\renewcommand{\arraystretch}{1.08}
\begin{adjustbox}{max width=\linewidth}
\begin{tabular*}{\columnwidth}{@{\extracolsep{\fill}}lcc@{}}
\toprule
\multicolumn{3}{@{}l}{\textbf{(a) Generation-side CTC}} \\
Backbone  & w/o gen.-CTC & w/ gen.-CTC \\
\midrule
CosyVoice2 & 0.3796 & \textbf{0.3521} \\
\midrule
\multicolumn{3}{@{}l}{\textbf{(b) GRPO refinement}} \\
Backbone & w/o GRPO & w/ GRPO \\
\midrule
Qwen3-TTS & \textbf{0.3542} & \textbf{0.3542} \\
GPT-SoVITS & 0.4221 & \textbf{0.3966} \\
VALL-E & 0.3860 & \textbf{0.3118} \\
CosyVoice2 & 0.3521 & \textbf{0.3043} \\
\bottomrule
\end{tabular*}
\end{adjustbox}
\end{table}

\subsection{Analysis of the CTC-Guided Interface}
\label{sec:interface_analysis}
\label{sec:ctc_duration}

To examine the design of the continuous interface, we compare alternative pooling strategies and conditioning representations using CosyVoice2, the strongest overall backbone on TORGO. All comparisons use Stage~2 models without GRPO under the text-disjoint, speaker-dependent protocol. We then analyze representation length to characterize the effect of CTC-guided compression.

\textbf{Pooling strategy.}
To test whether length reduction alone explains the benefit, uniform pooling divides the frame sequence into equally spaced segments with the same CTC-predicted segment count. WER increases from 0.3521 to 0.4592 and PER from 0.2844 to 0.3624 (Table~\ref{tab:ablation}). The result supports CTC-guided non-blank pooling over uniform compression. This comparison changes both pooling boundaries and the inclusion of blank-aligned frames.

\textbf{Conditioning representation.}
To assess whether continuous encoder features provide information beyond CTC predictions, we replace them with predicted-label embeddings or CTC posteriors. WER increases to 0.4072 with hard labels and 0.4305 with posteriors; both also increase PER (Table~\ref{tab:ablation}). Preserving label uncertainty alone therefore does not recover the benefit of continuous features. Additional linear-probe and t-SNE analyses appear in Figs.~\suppref{fig:probes} and~\suppref{fig:tsne} of the supplemental material.

\textbf{Duration Variability.}
To examine how CTC-guided compression addresses duration variability in dysarthric speech, we analyze the TORGO test set. The SSL encoder produces $T$ frame-level feature vectors, whose count reflects input duration. We discard blank-aligned frames and average features within each consecutive run of the same non-blank CTC label, yielding $N$ content vectors. We assess whether this compression reduces duration-related variability while making sequence length more closely reflect linguistic content. Fig.~\suppref{sup:fig:ctc_duration}(a) in the supplemental material additionally shows compression ratios by severity.

Fig.~\ref{fig:ctc_duration}(a) plots $T$ against reference character count, while panel~(b) plots $N$ against the same count. The corresponding Spearman correlations are 0.491 and 0.861, respectively, indicating that compressed length is more closely associated with text length.

Panel~(c) tests whether compression reduces duration-related variability across speakers saying the same text. We examine 40 texts spoken by at least three speakers. For each text, we compute the cross-speaker coefficient of variation (standard deviation divided by the mean) for $T$ and $N$. Each thin line connects the values before and after compression; downward lines indicate reduced variability. The thick red line connects the medians, which decrease from 0.324 to 0.079. Reductions occur for 37 of 40 texts, supporting the role of CTC-guided compression in mitigating the influence of atypical speech durations on the conditioning representation.

\begin{table}[!htbp]
\caption{Human evaluation with six listeners and nine utterances per dataset. Error denotes WER (\%) for TORGO and CER (\%) for CDSD. Rank denotes mean naturalness rank (1: best, 6: worst). Lower is better throughout. Bold indicates the best result.}
\label{tab:human_evaluation}
\centering\small
\setlength{\tabcolsep}{4pt}
\begin{adjustbox}{max width=\linewidth}
\begin{tabular*}{\columnwidth}{@{\extracolsep{\fill}}lcccc@{}}
\toprule
\multirow{2}{*}{Method} & \multicolumn{2}{c}{TORGO} & \multicolumn{2}{c}{CDSD} \\
\cmidrule(lr){2-3}\cmidrule(lr){4-5}
& Error & Rank & Error & Rank \\
\midrule
Original speech & 72.22 & 5.76 & 84.21 & 4.52 \\
Zero-shot ASR--TTS & 59.26 & 2.48 & 64.91 & 4.09 \\
Fine-tuned ASR--TTS & 51.85 & 2.24 & 26.32 & 2.19 \\
Unit-based DSR & 74.07 & 3.69 & 87.72 & 3.98 \\
Flow-matching DSR & 103.70 & 4.63 & 108.77 & 5.04 \\
CP-DSR (CosyVoice2) & \best{40.74} & \best{2.20} & \best{8.77} & \best{1.19} \\
\bottomrule
\end{tabular*}
\end{adjustbox}
\end{table}

\subsection{Ablation of Training Objectives}
\label{sec:ablation}

To assess the contributions of auxiliary content supervision and policy refinement, we ablate generation-side CTC and GRPO on the TORGO text-disjoint, speaker-dependent test set. The CTC ablation uses CosyVoice2 without GRPO, while the GRPO ablation compares supervised and refined models across all four backbones.

\textbf{Generation-side CTC.}
To isolate auxiliary content supervision, we remove the generation-side CTC loss while retaining frontend CTC and speech-token supervision. WER increases from 0.3521 to 0.3796 (Table~\ref{tab:training_ablation}(a)), indicating that the auxiliary objective improves reconstruction beyond speech-token supervision alone.

\textbf{GRPO refinement.}
To assess the additional benefit of policy refinement, we compare each supervised checkpoint with its GRPO-refined counterpart (Table~\ref{tab:training_ablation}(b)). GRPO reduces overall WER by 6.0\%, 19.2\%, and 13.6\% relative for GPT-SoVITS, VALL-E, and CosyVoice2, respectively, while Qwen3-TTS remains unchanged. The severity breakdown in Table~\suppref{sup:tab:grpo_ablation} of the supplemental material shows gains across all groups for the three improving backbones. For Qwen3-TTS, improvement on severe speech is offset by degradation on mild speech. GRPO therefore provides additional, backbone-dependent gains beyond supervised adaptation.

\subsection{Human Evaluation}
\label{sec:human_evaluation}

To assess whether automatic improvements correspond to listener-perceived benefits, we conduct a transcription and naturalness study with six listeners and nine utterances per dataset. Table~\ref{tab:human_evaluation} summarizes the results; Sec.~\suppref{sup:sec:listening} and Fig.~\suppref{fig:human_evaluation} of the supplemental material provide the questionnaire design and complete rank distributions.

CP-DSR achieves the lowest human transcription error on both datasets: 40.74\% WER on TORGO and 8.77\% CER on CDSD, compared with 51.85\% and 26.32\% for fine-tuned ASR--TTS. Its mean naturalness rank is comparable to the cascade on TORGO (2.20 versus 2.24) and better on CDSD (1.19 versus 2.19). These findings support improved intelligibility with competitive naturalness on the evaluated utterances.

\section{Limitations and Future Work}
% =========================================================================
\label{sec:limitations}

Future work will focus on streaming reconstruction and patient-voice preservation. The current system requires a complete input utterance; causal frontends, incremental CTC-guided compression, and chunked generation could reduce latency for real-time communication. Although native speaker conditioning provides timbre control, preserving patient-specific vocal identity remains challenging. We will explore better separation of content and timbre and speaker-aware training objectives to improve voice preservation while maintaining content accuracy.

\section{Conclusion}

We presented CP-DSR, a modular framework that adapts pre-trained token-based TTS models for dysarthric speech reconstruction through a CTC-guided continuous interface. By preserving continuous speech evidence while reducing temporal redundancy through linguistically guided compression, CP-DSR avoids the hard transcript bottleneck and enables pre-trained speech generators to reconstruct articulation, timing, and prosody. Experiments with four TTS backbones demonstrate the effectiveness and versatility of the proposed framework. On text-disjoint TORGO, all four variants outperform the reproduced baselines, with CP-DSR (CosyVoice2) achieving a 24.9\% relative WER reduction over the strongest baseline. Evaluations on unseen speakers, UASpeech, and Mandarin CDSD further support its applicability across different speakers, speech materials, and languages. Human listening tests also suggest improved intelligibility with competitive naturalness. Furthermore, ablation studies confirm the benefits of CTC-guided compression and continuous feature conditioning, while representation analyses show reduced duration dependence and improved content-oriented representations. Together, these findings highlight the potential of linguistically guided continuous conditioning for leveraging pre-trained speech generators in dysarthric speech reconstruction.

\FloatBarrier
\section*{Acknowledgement}
This work was supported by The Hong Kong Polytechnic University Departmental Collaborative Research Fund (Project ID: P0056428), an internal grant from The Hong Kong Polytechnic University (Project ID: P0048377), The Hong Kong Polytechnic University Collaborative Research with World-leading Research Groups Fund (Project ID: P0058097), and Research Grants Council Collaborative Research Fund (Ref: C5033-24G).

\bibliographystyle{unsrt}
\bibliography{ref}

\clearpage
\appendix
\section*{Supplementary Material}
This supplement provides complete result breakdowns, additional representation and consonant analyses, and patient-voice and listening-test details. Tables and figures continue the numbering of the main manuscript.

\section{Additional Reconstruction Results}
\subsection{Patient-Voice Configurations and Complementary Metrics}
\label{sup:sec:complementary}
To examine the trade-off between content accuracy and patient-voice preservation, we evaluate all configurations on the same TORGO text-disjoint, speaker-dependent test utterances. For each ASR recognizer, Piper and patient-conditioned CosyVoice2 synthesize identical recognized transcripts. The additional flow-matching variant uses patient-conditioned CosyVoice2 pseudo-targets and original LibriTTS recordings as self-reconstruction targets, while retaining its architecture without explicit speaker conditioning. Unit-based DSR and CP-DSR support patient-voice conditioning at inference. Each patient-conditioned system uses one fixed training recording per speaker: the longest eligible head-microphone recording containing 5--20 words.

\begin{table}[!htbp]
\caption{Complementary metrics on the TORGO text-disjoint, speaker-dependent test set. ZS/FT: zero-shot/fine-tuned ASR. CosyVoice2 cascades use patient-voice conditioning; flow-matching variants differ in their synthesis targets; all CP-DSR variants include GRPO. Bold/underlined values indicate the best/second-best reconstruction results. $^{\ast}$Self-comparison; excluded from ranking.}
\label{sup:tab:torgo_complementary}
\centering
\small
\setlength{\tabcolsep}{4pt}
\renewcommand{\arraystretch}{1.08}
\begin{adjustbox}{max width=\linewidth}
\begin{tabular}{@{}lccc@{}}
\toprule
Method & PER $\downarrow$ & UTMOS $\uparrow$ & SS $\uparrow$ \\
\midrule
Original dysarthric speech & 0.5059 & 2.3784 & $1.0000^{\ast}$ \\
\midrule
ZS ASR--TTS (Piper) & 0.4661 & \textbf{3.9619} & 0.0113 \\
FT ASR--TTS (Piper) & 0.3147 & \underline{3.9584} & 0.0153 \\
ZS ASR--TTS (CosyVoice2) & 0.7712 & 2.7416 & \textbf{0.3006} \\
FT ASR--TTS (CosyVoice2) & 0.7047 & 2.7110 & \underline{0.2964} \\
Unit-based DSR & 0.4388 & 3.2747 & 0.1842 \\
Flow-matching DSR (Piper) & 0.5991 & 3.3584 & 0.0281 \\
Flow-matching DSR (patient) & 0.9068 & 1.9059 & 0.1901 \\
CP-DSR (Qwen3-TTS) & 0.3178 & 3.1457 & 0.1346 \\
CP-DSR (GPT-SoVITS) & 0.3694 & 2.8741 & 0.1773 \\
CP-DSR (VALL-E) & \underline{0.2625} & 2.9406 & 0.1645 \\
\textbf{CP-DSR (CosyVoice2)} & \textbf{0.2326} & 3.7503 & 0.1972 \\
\bottomrule
\end{tabular}
\end{adjustbox}
\end{table}
Table~\ref{sup:tab:torgo_complementary} retains all backbones and synthesis configurations. CosyVoice2 has the best PER and the highest UTMOS and SS among non-cascaded systems; the other CP-DSR backbones do not consistently lead in quality or similarity. Patient-voice adaptation increases flow-matching SS from 0.0281 to 0.1901, but also increases PER from 0.5991 to 0.9068. The cascades show a similar separation between content accuracy and voice similarity: the patient-conditioned variants have higher SS than Piper variants but substantially higher PER.

\subsection{GRPO across Severity Groups}
\label{sup:sec:grpo}
To determine whether aggregate GRPO gains are concentrated in one severity group, Table~\ref{sup:tab:grpo_ablation} reports all groups. GPT-SoVITS, VALL-E, and CosyVoice2 improve across every group. Qwen3-TTS improves slightly on severe speech, worsens on mild speech, and remains unchanged on moderate speech, leaving its overall WER unchanged.
\begin{table}[!htbp]
\caption{GRPO ablation on TORGO: WER ($\downarrow$) before and after Stage~3. Bold values indicate the better result within each backbone, including ties.}
\label{sup:tab:grpo_ablation}
\centering
\small
\setlength{\tabcolsep}{4pt}
\renewcommand{\arraystretch}{1.08}
\begin{adjustbox}{max width=\linewidth}
\begin{tabular}{@{}lcccc@{}}
\toprule
Setting & Mild & Moderate & Severe & Overall \\
\midrule
\multicolumn{5}{@{}l}{\emph{Qwen3-TTS}} \\
w/o GRPO & \textbf{0.2148} & \textbf{0.3255} & 0.4703 & \textbf{0.3542} \\
w/ GRPO & 0.2218 & \textbf{0.3255} & \textbf{0.4653} & \textbf{0.3542} \\
\midrule
\multicolumn{5}{@{}l}{\emph{GPT-SoVITS}} \\
w/o GRPO & 0.2817 & 0.3843 & 0.5446 & 0.4221 \\
w/ GRPO & \textbf{0.2641} & \textbf{0.3451} & \textbf{0.5223} & \textbf{0.3966} \\
\midrule
\multicolumn{5}{@{}l}{\emph{VALL-E}} \\
w/o GRPO & 0.2218 & 0.3373 & 0.5322 & 0.3860 \\
w/ GRPO & \textbf{0.1620} & \textbf{0.2392} & \textbf{0.4629} & \textbf{0.3118} \\
\midrule
\multicolumn{5}{@{}l}{\emph{CosyVoice2}} \\
w/o GRPO & 0.2250 & 0.3020 & 0.4730 & 0.3521 \\
w/ GRPO & \textbf{0.1901} & \textbf{0.2588} & \textbf{0.4134} & \textbf{0.3043} \\
\bottomrule
\end{tabular}
\end{adjustbox}
\end{table}
\section{Additional Analyses}
\subsection{Reconstruction across Consonant Classes}
\label{sec:phoneme_error_analysis}

To further investigate whether CP-DSR improves the reconstruction of different speech sounds, we analyze consonant errors according to their manner of articulation. We focus on four categories shared by English and Mandarin~\cite{ipa2020}: affricates, fricatives, stops, and nasals. These categories represent distinct articulatory mechanisms, allowing us to examine whether reconstruction improvements vary across consonant types. We convert ASR transcripts into phoneme sequences for the TORGO severe subset and tone-free initial-consonant sequences for the CDSD test set. For each category, the mismatch rate is calculated as the number of substitutions and deletions divided by the total number of reference units in that category, excluding insertions.

\begin{figure}[!htbp]
\centering
\includegraphics[width=\columnwidth]{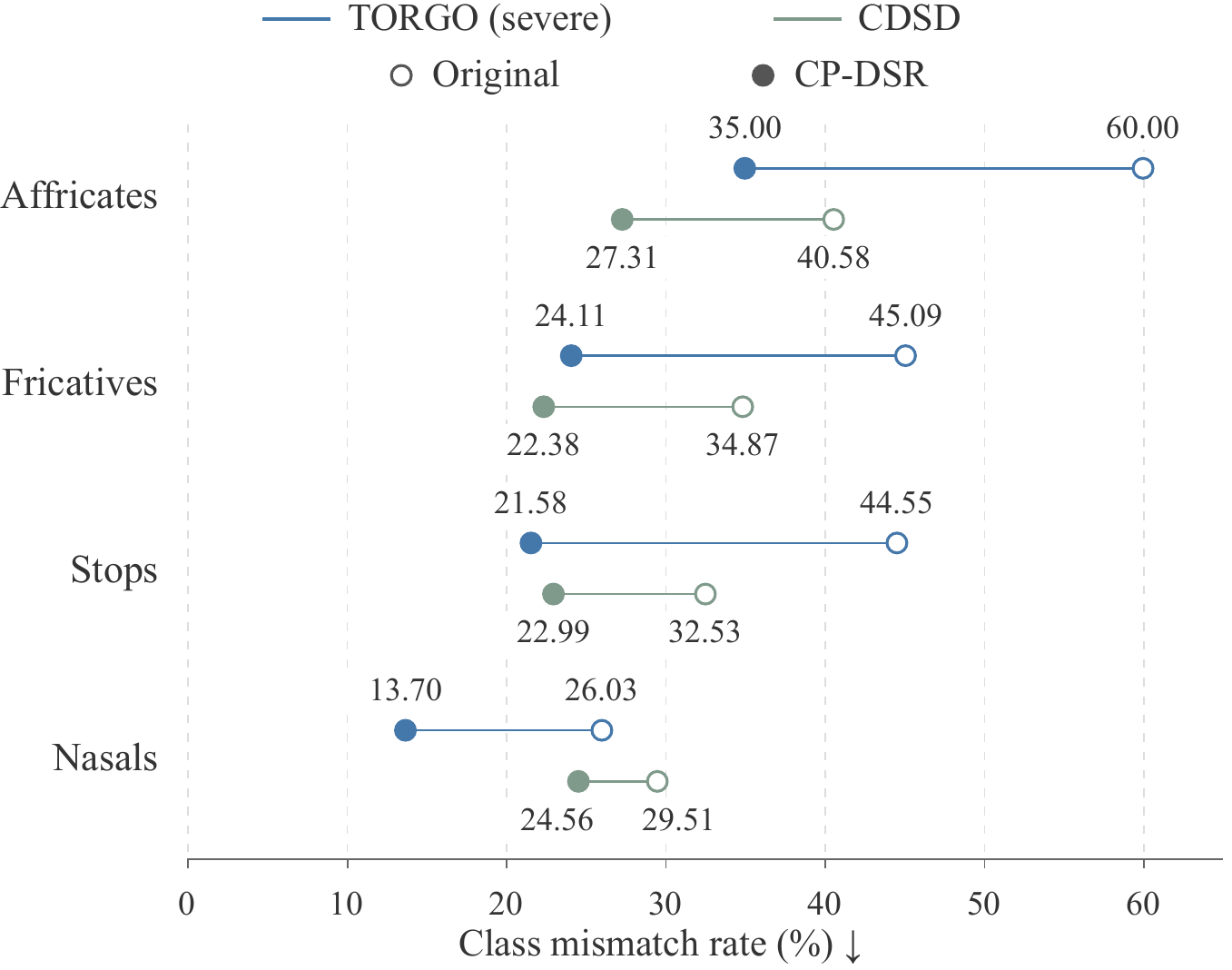}
\caption{Consonant-class mismatch rates before and after CP-DSR reconstruction on the TORGO severe subset (blue) and the CDSD test set (green). Open and filled circles denote original speech and CP-DSR, respectively; connecting lines show the change within each class. Rates are derived from ASR transcripts using phoneme sequences for TORGO and tone-free initial-consonant sequences for CDSD. TORGO reconstruction results are averaged over three GRPO runs. Values are percentages shown to two decimal places.}
\label{fig:phoneme_error_analysis}
\end{figure}

As shown in Fig.~\ref{fig:phoneme_error_analysis}, CP-DSR reduces mismatch rates across all four classes in both datasets. On TORGO, the largest absolute reduction occurs for affricates (60.00\% to 35.00\%), followed by stops (44.55\% to 21.58\%) and fricatives (45.09\% to 24.11\%). On CDSD, affricates and fricatives also show the largest reductions, from 40.58\% to 27.31\% and from 34.87\% to 22.38\%, respectively, whereas nasals improve more modestly (29.51\% to 24.56\%). These results show consistent reductions in text-derived mismatches across consonant classes, with substantial gains for affricates and fricatives in both languages.

\subsection{Complete Compression Analysis}
\label{sup:sec:compression}
\begin{figure}[!htbp]
\centering
\includegraphics[width=\columnwidth]{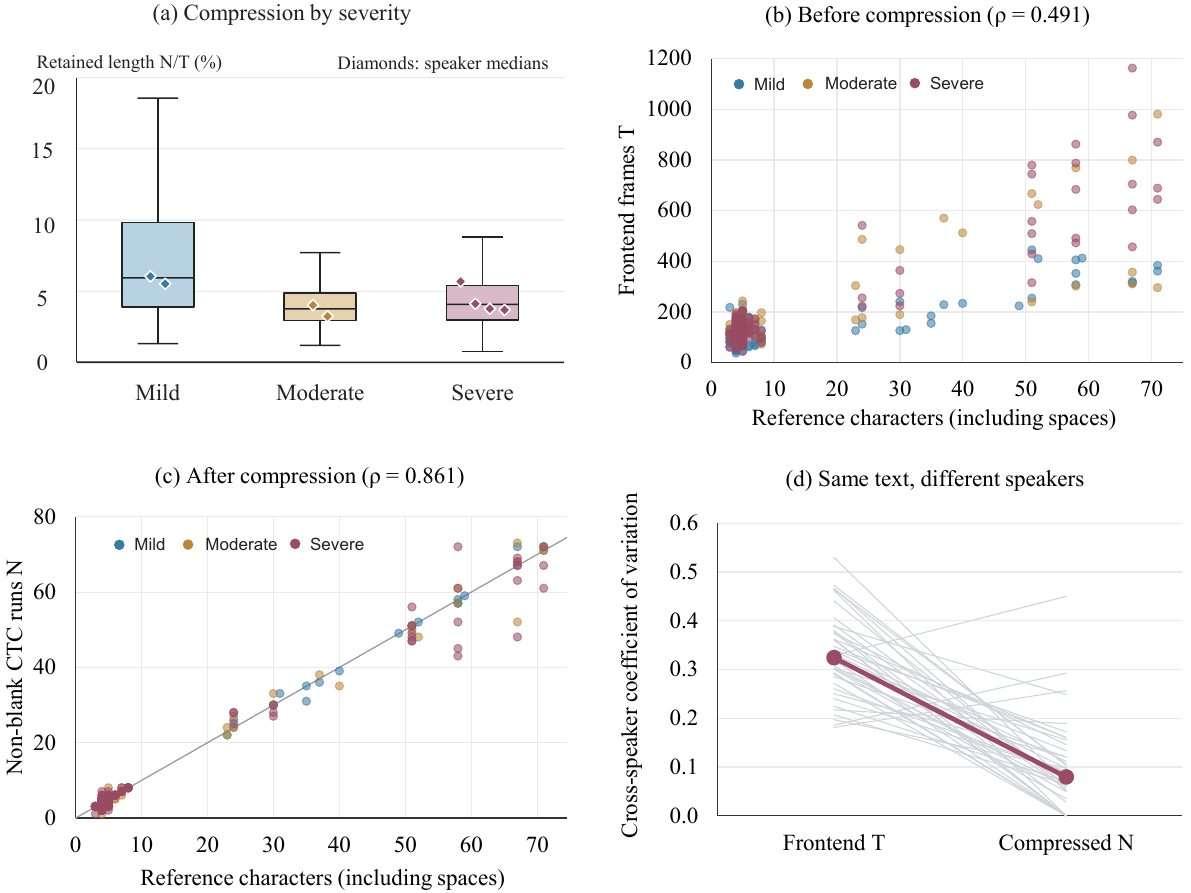}
\caption{Effects of CTC-guided compression on representation length in TORGO. (a) Retained-length ratio $N/T$ across severity groups, with diamonds indicating speaker-level medians. Boxes span the interquartile range (IQR), center lines mark medians, and whiskers reach observations within 1.5 IQRs of the box boundaries; outliers are omitted. (b,c) Frame count $T$ and compressed run count $N$ versus reference character count, with $\rho$ denoting Spearman correlation. (d) Cross-speaker coefficients of variation for 40 shared texts before and after compression; the thick line indicates the median.}
\label{sup:fig:ctc_duration}
\end{figure}

To characterize the amount of compression across severity groups, Fig.~\ref{sup:fig:ctc_duration} includes the retained-length ratio omitted from the compact main-text figure. The median ratios are 5.93\%, 3.75\%, and 4.07\% for mild, moderate, and severe speech, respectively, without a monotonic severity trend. For the matched-text analysis, each of the 40 texts is spoken by at least three speakers, and repeated recordings are averaged within each speaker--text pair before computing cross-speaker variation.
\subsection{Content and Speaker-Related Information}
\label{sec:tsne}

\begin{figure}[!htbp]
\centering
\includegraphics[width=0.92\textwidth]{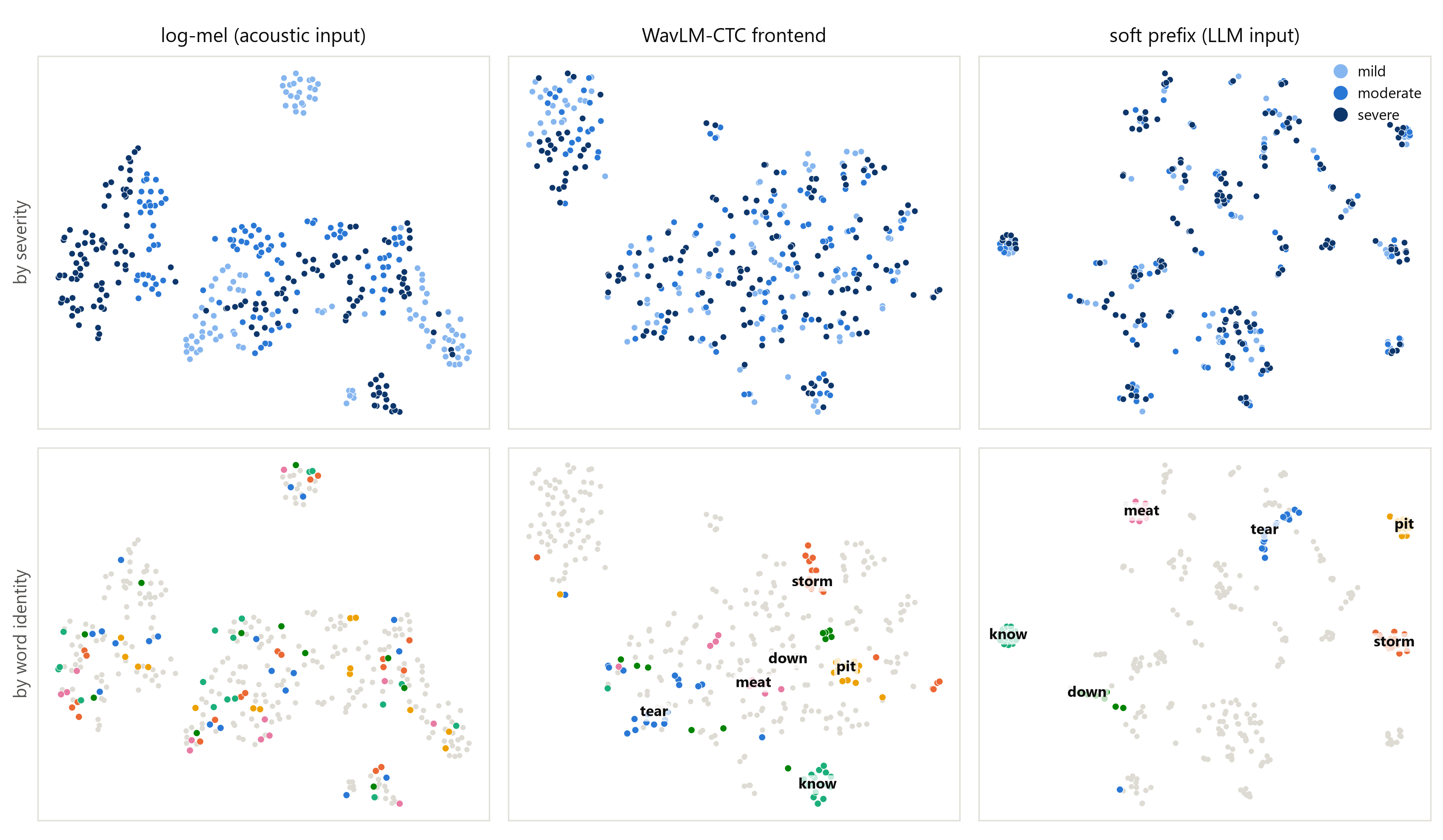}
\caption{t-SNE of three utterance-level representations from held-out TORGO speech: source log-mel features, SSL-CTC frame features $\mathbf{H}$ before compression, and the soft prefix $\mathbf{E}$ after CTC-guided compression and speech adaptation. Each column is an independent t-SNE projection. Colors denote severity groups (top row) and word identity (bottom row; gray points denote other utterances).}
\label{fig:tsne}
\end{figure}

We analyze how linguistic content and speaker-related variation change across the reconstruction pipeline. Fig.~\ref{fig:tsne} compares three representations: log-mel features extracted from the source waveform, the frame-level features $\mathbf{H}$ produced by the CTC-fine-tuned SSL encoder before compression, and the soft prefix $\mathbf{E}$ supplied to the speech-token generator. The log-mel features serve as an acoustic baseline for this analysis, not as the actual input to the SSL encoder, which receives the waveform $x$. The soft prefix follows both CTC-guided compression and adaptation:
$\mathbf{H}\rightarrow\mathbf{Z}\rightarrow\mathbf{E}$, where
$\mathbf{Z}$ denotes the pooled continuous content sequence and
$\mathbf{E}=\operatorname{Enc}(\mathbf{Z})$ is the speech adaptor output.

\definecolor{probeword}{HTML}{009E73}
\definecolor{probesev}{HTML}{0072B2}
\definecolor{probespk}{HTML}{D55E00}
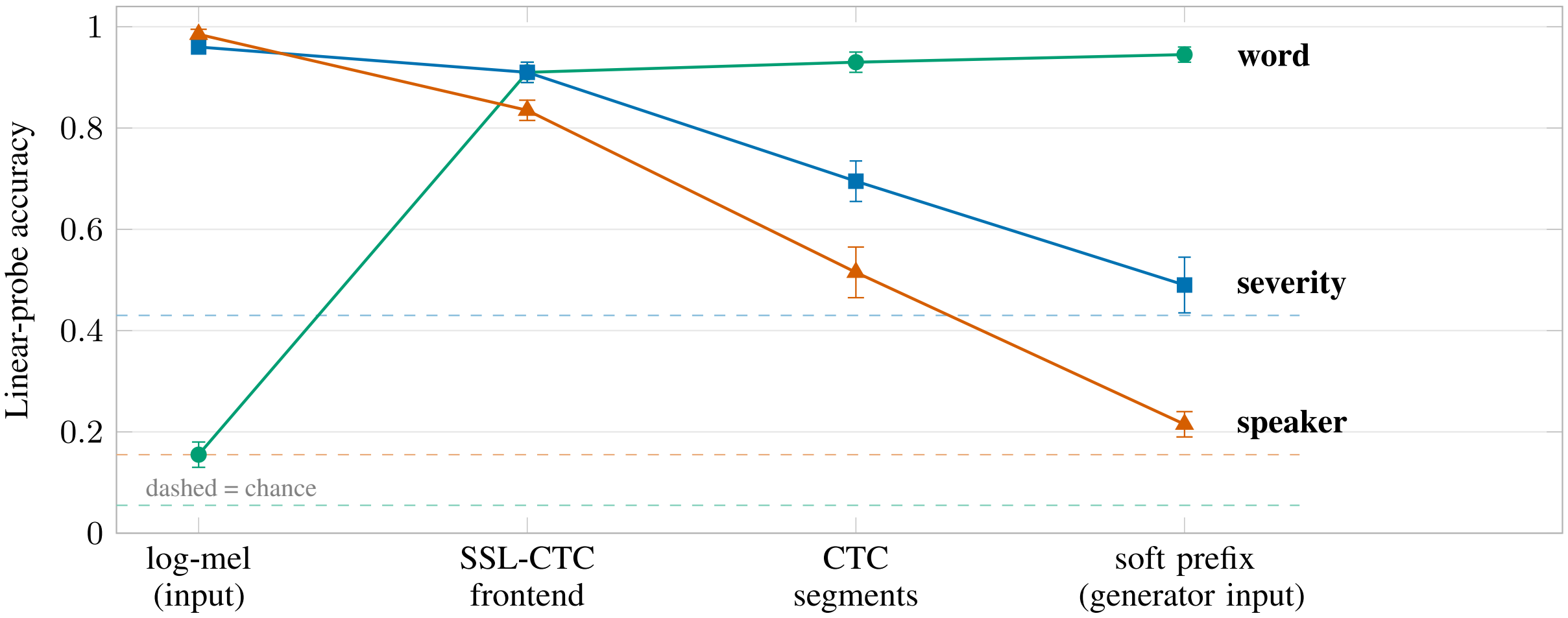
\begin{figure}[!htbp]
\centering
\resizebox{0.97\columnwidth}{!}{%
\begin{tikzpicture}
\begin{axis}[
  width=0.93\columnwidth, height=6.6cm,
  xmin=0.75, xmax=5.15, ymin=0, ymax=1.04,
  xtick={1,2,3,4},
  xticklabels={{log-mel\\(input)},{SSL-CTC\\frontend},{CTC\\segments},{soft prefix\\\mbox{(generator input)}}},
  xticklabel style={font=\footnotesize, align=center, text width=2cm},
  yticklabel style={font=\footnotesize},
  ylabel={Linear-probe accuracy}, ylabel style={font=\small},
  ymajorgrids, grid style={gray!18},
  axis line style={gray!60}, tick style={gray!60},
  clip=false,
]
% chance levels (dashed)
\addplot[probesev!50, dashed, thin, domain=0.75:4.35] {0.43};
\addplot[probespk!50, dashed, thin, domain=0.75:4.35] {0.155};
\addplot[probeword!50, dashed, thin, domain=0.75:4.35] {0.055};
\node[font=\scriptsize, gray, anchor=west] at (axis cs:0.8,0.09) {dashed = chance};
% word probe
\addplot[probeword, thick, mark=*, mark size=1.8pt,
  error bars/.cd, y dir=both, y explicit, error bar style={probeword, thin}]
  coordinates {(1,0.155)+-(0,0.025) (2,0.91)+-(0,0.02) (3,0.93)+-(0,0.02) (4,0.945)+-(0,0.015)};
\node[font=\small\bfseries, anchor=west] at (axis cs:4.12,0.945) {word};
% severity probe
\addplot[probesev, thick, mark=square*, mark size=1.7pt,
  error bars/.cd, y dir=both, y explicit, error bar style={probesev, thin}]
  coordinates {(1,0.96)+-(0,0.01) (2,0.91)+-(0,0.02) (3,0.695)+-(0,0.04) (4,0.49)+-(0,0.055)};
\node[font=\small\bfseries, anchor=west] at (axis cs:4.12,0.49) {severity};
% speaker probe
\addplot[probespk, thick, mark=triangle*, mark size=2.2pt,
  error bars/.cd, y dir=both, y explicit, error bar style={probespk, thin}]
  coordinates {(1,0.985)+-(0,0.01) (2,0.835)+-(0,0.02) (3,0.515)+-(0,0.05) (4,0.215)+-(0,0.025)};
\node[font=\small\bfseries, anchor=west] at (axis cs:4.12,0.215) {speaker};
\end{axis}
\end{tikzpicture}}
\caption{Linear-probe accuracy (5-fold cross-validation) for word identity, severity, and speaker identity using source log-mel features, SSL-CTC features $\mathbf{H}$, compressed content vectors $\mathbf{Z}$, and the adapted soft prefix $\mathbf{E}$. Compared with Fig.~\ref{fig:tsne}, this analysis additionally examines $\mathbf{Z}$ before the speech adaptor. Dashed lines indicate the corresponding chance levels.}
\label{fig:probes}
\end{figure}

In Fig.~\ref{fig:tsne}, the log-mel representations exhibit strong clustering by severity. This structure weakens in the frontend features $\mathbf{H}$, while the adapted soft prefix $\mathbf{E}$ shows less visible separation by severity and more compact word-identity clusters. These visualizations suggest a shift toward content-oriented
representations after compression and adaptation.

Fig.~\ref{fig:probes} complements the visualization with linear probes at four positions: log-mel features, $\mathbf{H}$, $\mathbf{Z}$, and $\mathbf{E}$. Including $\mathbf{Z}$ makes it possible to examine the representations before and after the speech adaptor separately. Word-identity classification accuracy increases from near chance to approximately 0.95, whereas severity and speaker classification accuracies decrease toward their respective chance levels. Together, these results suggest that the interface preserves linearly accessible linguistic content while making dysarthria severity less predictable from the learned representations. This pattern is consistent with the intended separation of content recovery from acoustic generation and motivates explicit speaker conditioning rather than relying on the content prefix alone to preserve timbre.

\section{Listening-Test Procedure and Rank Distributions}
\label{sup:sec:listening}
To complement the aggregate human scores, this section records the questionnaire design and naturalness rank distributions. Six listeners evaluate nine utterances per dataset. The TORGO subset contains two isolated words and seven sentences from moderate or severe speakers. Each utterance has six versions: original speech, zero-shot and fine-tuned ASR--TTS with Piper, unit-based DSR, flow-matching DSR, and CP-DSR (CosyVoice2) with GRPO. System identities are concealed, and each task begins with dataset-specific practice.

For transcription, six complementary questionnaires assign versions across listeners so that each utterance--system pair receives one transcription, without a listener transcribing multiple versions of the same utterance. Reference texts are unavailable; blank responses count as deletions. Human WER and CER use normalized transcripts for TORGO and CDSD, respectively. For naturalness, listeners rank all six versions in randomized order from 1 (most natural) to 6 (least natural), yielding 54 rankings per system and dataset. Practice trials are excluded.
\begin{figure}[!htbp]
\centering
\includegraphics[width=\textwidth]{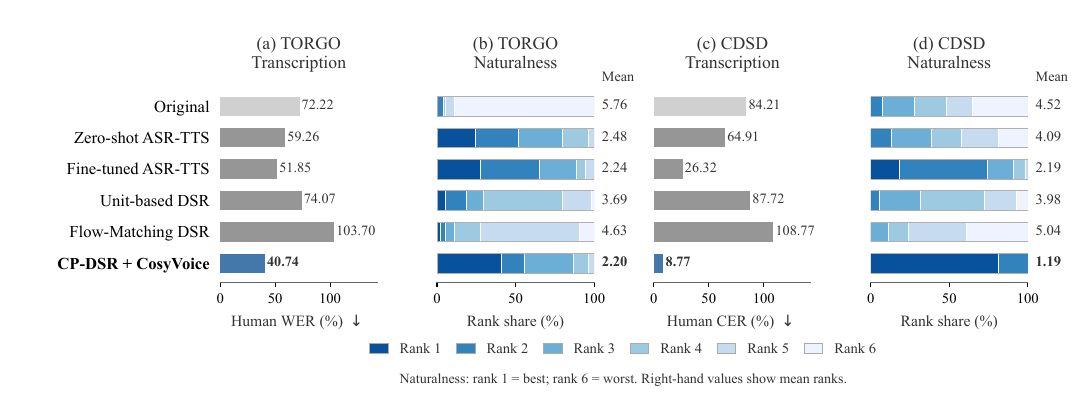}
\caption{Human evaluation on TORGO and CDSD. (a), (c) Human transcription WER and CER, respectively; lower values are better. (b), (d) Naturalness rank distributions from six listeners evaluating nine utterances per dataset. Darker blue indicates better ranks, from 1 (most natural) to 6 (least natural); values on the right are mean ranks. All methods use the same utterances within each dataset. Practice trials are excluded.}
\label{fig:human_evaluation}
\end{figure}

Fig.~\ref{fig:human_evaluation} shows the complete results. On TORGO, CP-DSR and fine-tuned ASR--TTS have comparable mean naturalness ranks (2.20 and 2.24), with first-place shares of 40.7\% and 27.8\%, respectively. On CDSD, CP-DSR receives first place in 81.5\% of rankings and second place in the remainder. These findings describe the evaluated small sample and complement the larger automatic evaluation.
\end{document}